\documentclass[a4paper,fleqn]{cas-dc}
\makeatletter
\providecommand{\insert@pcolumn}{\insert@column}
\makeatother
\usepackage[authoryear]{natbib}
\usepackage{tabularx,booktabs,array,makecell}
\usepackage{graphicx}
\usepackage{microtype}
\usepackage{placeins}
\usepackage{float}
\restylefloat{figure}
\restylefloat{table}
\usepackage{xurl}
\begin{document}
\let\WriteBookmarks\relax
\renewcommand{\topfraction}{0.90}
\renewcommand{\bottomfraction}{0.80}
\renewcommand{\textfraction}{0.08}
\renewcommand{\floatpagefraction}{0.75}
\renewcommand{\dbltopfraction}{0.90}
\renewcommand{\dblfloatpagefraction}{0.75}

\shorttitle{Hybrid quantum range queries}
\shortauthors{Liu et~al.}

\title[mode=title]{Rethinking uncertain geographic context and scale in urban trajectory data through hybrid quantum range queries}
\tnotemark[1]
\tnotetext[1]{Preprint submitted to Elsevier.}

\author[1]{Zhihang Liu}[orcid=0009-0000-6281-418X]
\ead{zhihangliu@link.cuhk.edu.hk}

\author[1,2]{Mei-Po Kwan}[orcid=0000-0001-8602-9258]
\ead{mpk654@gmail.com}

\author[3]{Jinlin Wu}[orcid=0009-0009-3279-5374]
\ead{jwu923@connect.hkust-gz.edu.cn}

\author[4]{Hao Li}[orcid=0000-0002-6336-8772]
\cormark[1]
\ead{hao.li@nus.edu.sg}

\affiliation[1]{organization={Institute of Space and Earth Information Science, The Chinese University of Hong Kong},
            city={Shatin},
            postcode={999077},
            state={Hong Kong SAR},
            country={China}}
\affiliation[2]{organization={Department of Geography and Resource Management, The Chinese University of Hong Kong},
            city={Shatin},
            postcode={999077},
            state={Hong Kong SAR},
            country={China}}
\affiliation[3]{organization={Urban Governance and Design Thrust, The Hong Kong University of Science and Technology (Guangzhou)},
            city={Guangzhou},
            postcode={511400},
            state={Guangdong},
            country={China}}
\affiliation[4]{organization={Department of Geography, National University of Singapore},
            city={Singapore},
            postcode={117570},
            country={Singapore}}

\cortext[cor1]{Corresponding author}

\begin{abstract}
Spatiotemporal range queries, which retrieve trajectory records within a chosen place and period, underpin urban traffic, exposure and emergency analyses. As quantum computing enters the urban field, hybrid quantum algorithms show great potential to make this step cheaper. Yet, as the uncertain geographic context problem (UGCoP) indicates, the query window defines the analytical context. If quantum queries are cheaper only at certain window sizes, computational advantage could quietly steer context selection, a hypothesis untested on real urban trajectory data. Using 101 million trajectory records from 13 cities, we benchmarked a hybrid quantum range-query algorithm against the cheapest classical route producing the same result at the same declared prices. The quantum algorithm was usually costlier, by a median factor of 33, yet simply enlarging the window reversed the cost ordering in 1,060 adjacent-scale pairs across 11 cities, cutting the median quantum cost from 3.9 to 0.46 times the classical cost. The reversal held under all 45 price combinations and with amplitude amplification, and quantum-favourable windows clustered where trajectories were dense. More importantly, crossing into the advantage zone did not improve speed reconstruction, whereas mobile-monitoring estimates worsened 15.7 percentage points more often than after non-crossing enlargements. In UGCoP terms, a computationally cheaper window is not necessarily a better background. When query cost rather than the task determines the window, computational advantage can become a new source of uncertainty in geographic context through the scale it selects. Our proposed checklist therefore requires the task to fix the background before comparing retrieval routes.
\end{abstract}

\begin{keywords}
urban mobility \sep quantum range query \sep scale reversal \sep geographic context \sep observation coverage \sep quantum urbanism
\end{keywords}

\maketitle

\section{Introduction}\label{sec:1}

Spatiotemporal range queries retrieve trajectory records that fall within a chosen place and period, and they are the first step in many urban analyses. Location records from taxis and other GPS-equipped vehicles become traffic information only after the relevant records have been selected and aggregated \citep{Herrera2010}. Repeated vehicle measurements reveal fine-scale pollution patterns only through choices of where and when readings are pooled \citep{Apte2017}. Trajectory indexing and trajectory data mining have therefore treated range retrieval as a core operation \citep{Pfoser2000,Zheng2015}. The window of such a query is more than a technical parameter. Changing the analytical unit can change statistical relationships \citep{Fotheringham1991}. In urban mobility, the efficiency and equality of combining public transit with bike-sharing differ between the city-wide and the local scale \citep{Liu2024b}, and in a multilayer-network model of Shenzhen, lockdowns confined to precisely identified high-risk grid cells lowered the modelled probability of restaurant closures \citep{Liu2023}. The uncertain geographic context problem (UGCoP) asks whether the spatial and temporal context used in an analysis is the context that actually shapes the outcome \citep{Kwan2012}. A query window therefore also defines the background that an urban estimate represents.

Quantum computing has entered urban research and the agenda for future cities. Quantum urbanism treats quantum technology as a further layer of urban infrastructure for transport, environmental management and governance \citep{BashirpourBonab2023,Yigitcanlar2025}, and many of these uses would begin with a range query. Quantum random-access memory allows stored data to be read in superposition \citep{Giovannetti2008}. The quantum range query itself originates with the quantum B+ tree, which returns the matching records as a quantum state ready for further quantum computation \citep{Liu2024a}, and database research has begun to choose between classical and quantum execution plans \citep{Chen2026}. The promise is that a quantum route could test candidate records together rather than one by one, and so lower the access cost of this first step.

That expected saving in access cost does not follow automatically. Whether a quantum route is cheaper depends on often-omitted costs of loading data, preparing states and reading out results, and on the strength of the classical comparator, while the number of matches, the number of candidates and the cost of each attempt make the comparison change with window size. A theoretical quantum speed-up can vanish once those costs are counted, or once the best classical method is used as the comparator \citep{Aaronson2015,Hoefler2023,Jaques2025}. Classical range queries are not naive scans either, because spatial indexes discard most records before any detailed test \citep{Bentley1975,Guttman1984,Pfoser2000}. A study that extended quantum range queries to three-dimensional trajectory segments found modelled speed-ups in index input-output counts of 2.03 to 64.70 times at 1\% selectivity, the share of indexed records a query returns, and these fell below one for small archives or low selectivities on dense urban data \citep{Li2026}. The present study extends that work to paired windows over real point records, with a common output, stronger classical comparators, a price sweep and held-out urban tasks (Supplementary Section S8).

If the relative cost of quantum access changes with window size, access cost can select the urban background in place of the analytical task, and computational advantage can become a new source of uncertainty in geographic context. An analyst evaluating a quantum service could then be drawn towards the windows where that service performs well. We call this risk cost-led context selection. \citet{Kwan2012} showed that estimates of contextual effects depend on how the contextual unit is delineated, because the places that exert an influence and the times at which people experience it are uncertain. Later studies found that ignoring the spatiotemporal variability of air pollution and individual daily movement makes exposure estimates diverge \citep{Park2017}, and that moving the context from a home buffer to a workplace or an activity space changes the estimated relationship between the built environment and obesity \citep{Zhao2018}. Once daily activities are included, neighbourhood-effect estimates based only on the residence are altered by movement and averaging \citep{Kwan2018}. The problem is compounded when evidence is resampled onto a grid that does not match the unit at which decisions are made \citep{Liu2027}. These studies ask how the context and scale of an analysis should be delineated. This paper asks whether access cost can replace the analytical task in that delineation, and whether a window chosen because it is cheaper to retrieve is also a better background. Cost-led context selection is thus a risk to be evaluated, not a practice we observed in any organization. The question also extends a familiar caution in urban data studies, that abundant records do not explain themselves and that the infrastructures through which data become actionable carry their own assumptions \citep{Kitchin2014a,Kitchin2014b,Batty2013}.

\begin{figure*}[!t]
\centering
\includegraphics[width=\linewidth]{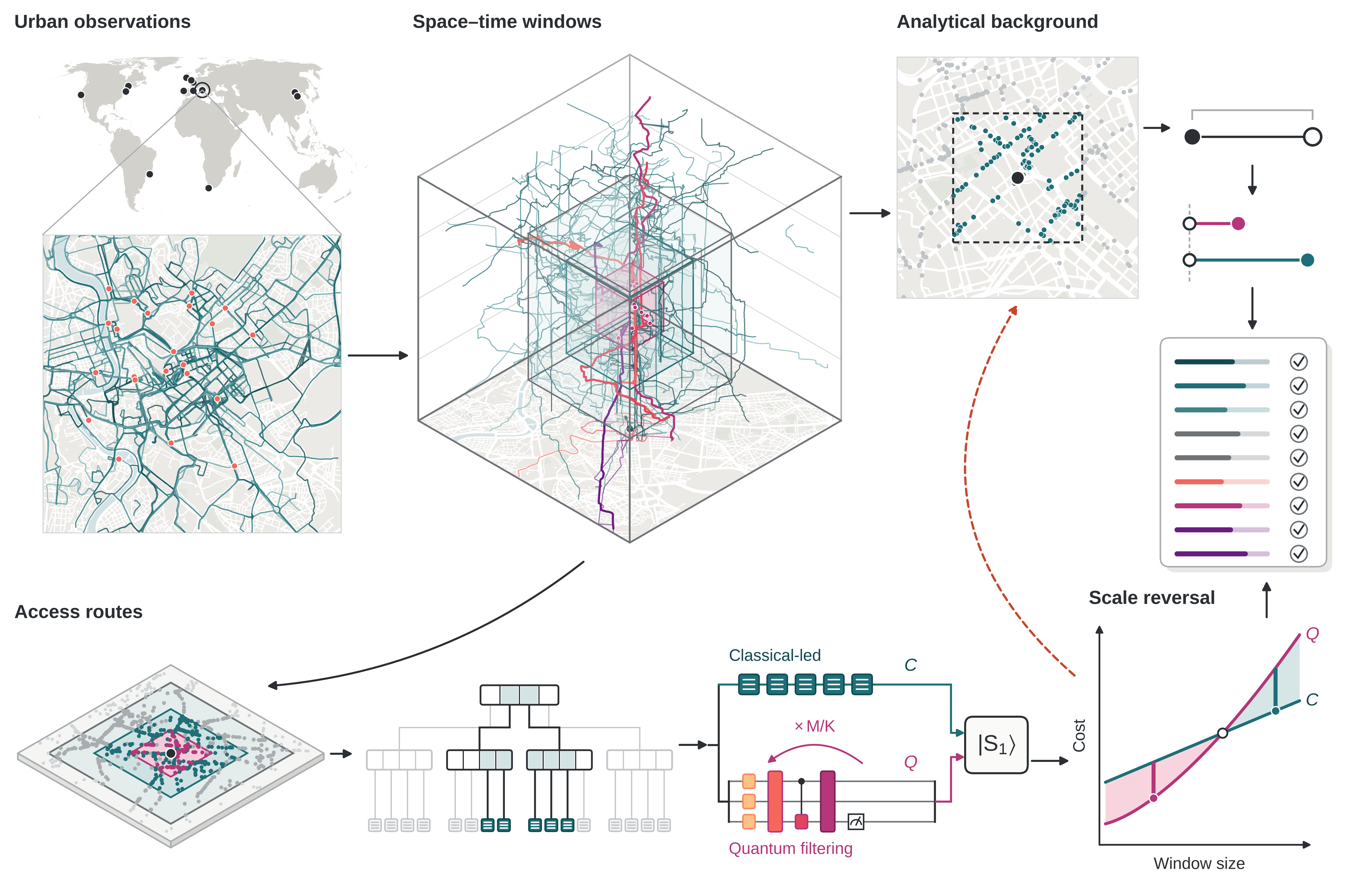}
\caption{One space-time window, two decisions. The top row shows the 13 cities of the access cohort and taxi trajectories in central Rome (07:00--09:00, 21 February 2014). The cube shows 40 min of real taxi paths over a 6 km tile and three illustrative nested windows; each source-day registers 648 windows. The same window is also the analytical background, whose records estimate a held-out reading. The bottom row shows records reached through a fan-out-4 index. Classical-led preparation resolves the matching records before preparing the output state, at cost C. Quantum filtering, the hybrid quantum algorithm, prepares a frontier of M $\geq$ K candidates and repeats prepare-and-test about M/K times, at cost Q = P + (M/K)H. Both routes return the same coherent state over the K matches, and enlarging a window can reverse the sign of D = $\log_2$(Q/C). The dashed arrow marks the risk of choosing a background because it lowers access cost. The index, circuit and cost curves are schematic. Basemaps from Natural Earth; street data \textcopyright{} OpenStreetMap contributors (ODbL).}
\label{fig:1}
\end{figure*}

Figure~\ref{fig:1} sets out how this paper examines these phenomena. The same space-time window plays two roles. It is the query whose two access routes are priced, and it is the background whose records estimate a held-out urban reading. Using 101 million trajectory records from 14 sources in 13 cities, we compared quantum filtering with the cheapest classical route that produces the same output under declared logical prices, for windows from 250 m to 10 km wide and from 15 min to 24 h long. We then enlarged each window one step at a time and asked two key questions of every enlargement: (1) Does it reverse the cost ordering? (2) Does the larger window give a better estimate in mobile pollution monitoring and in reconstructing observed movement speeds?

These two questions received different answers. Although quantum filtering remained far costlier in most windows, enlarging a window reversed the cost ordering in 11 of the 13 cities, and the reversal appeared at every price tested. The windows that crossed into lower quantum cost were nevertheless not better urban backgrounds. Speed reconstruction did not improve, and mobile monitoring worsened more often than after comparable enlargements. Based on these findings, the paper makes three contributions:

\begin{enumerate}
    \item It identifies and bounds scale reversal in quantum range queries, establishing the cities, prices and access routes under which it holds.
    \item It reveals the conflict between scale reversal and the uncertain geographic context problem (UGCoP), and the risk that follows, because a cheaper window can pull the urban background toward access cost rather than toward the analytical task.
    \item It shows that computational advantage and analytical suitability are separate, and it turns this separation into an evaluation checklist that fixes the background by the task before retrieval routes are compared.
\end{enumerate}

In the rest of the paper, Section~\ref{sec:2} describes the data and design, Section~\ref{sec:3} reports the results and Section~\ref{sec:4} discusses their implications.

\section{Experimental design and data}\label{sec:2}

The design follows Fig.~\ref{fig:1}. We registered a fixed grid of space-time windows in each city (Section~\ref{sec:2.1}). For every window, we counted the work of two routes that return the same output (Section~\ref{sec:2.2}). We then used each window as the background of a held-out estimate (Section~\ref{sec:2.3}) and compared the windows on either side of an enlargement (Section~\ref{sec:2.4}). Implementation details and additional checks are given in the Supplementary Information.

\subsection{Mobility observations in 13 cities and space-time query windows}\label{sec:2.1}

The access cohort, the set of sources on which all cost comparisons are based, comprised 14 sources in 13 cities, 107 source-days (one source on one indexing day) and 101,240,625 eligible point records (Table~\ref{tab:1}). Beijing contributed taxi and personal-GPS sources but counted as one city. The others were monitoring vehicles, buses, minibuses, travel-app records, school walking journeys and uploaded tracks of unresolved mode, and Brighton was one participant with one phone placement. These are contrasting observation systems, not a probability sample of cities or of residents. Supplementary Table S2 records releases and task exclusions. Zurich and Portici enter only the monitoring task of Section~\ref{sec:2.3}.

\begin{table*}[!t]
\centering
{\scriptsize
\setlength{\tabcolsep}{2pt}
\begin{tabularx}{\linewidth}{>{\hsize=1.322\hsize\raggedright\arraybackslash}X >{\hsize=1.627\hsize\raggedright\arraybackslash}X >{\hsize=1.119\hsize\raggedright\arraybackslash}X >{\hsize=0.407\hsize\raggedleft\arraybackslash}X >{\hsize=0.814\hsize\raggedleft\arraybackslash}X >{\hsize=0.711\hsize\raggedleft\arraybackslash}X}
\toprule
\textbf{City / source} & \textbf{Observation type} & \textbf{Data source} & \textbf{Days} & \textbf{$Q<C$ / nonempty windows} & \textbf{Forward / reverse / all pairs} \\
\midrule
Beijing / T-Drive & Taxi records & \citet{Yuan2010} & 7 & 208 / 3,305 & 330 / 0 / 4,960 \\
Beijing / GeoLife & Personal GPS & \citet{Zheng2009} & 8 & 4 / 265 & 8 / 0 / 257 \\
Jinan & Monitoring taxis & \citet{JinanEcologyandEnvironmentBureau2025} & 8 & 232 / 2,460 & 345 / 0 / 3,376 \\
Dublin & Monitoring vehicle & \citet{Aclima2022} & 8 & 30 / 282 & 41 / 9 / 288 \\
Porto & Taxi trips & \citet{UCIMachineLearningRepository2015} & 8 & 2 / 240 & 4 / 0 / 328 \\
Montréal & Travel-app trips & \citet{VilledeMontreal2017} & 8 & 18 / 1,253 & 32 / 0 / 1,655 \\
Barcelona & School walking journeys & \citet{Larroya2023} & 8 & 0 / 85 & 0 / 0 / 38 \\
Rio de Janeiro & Bus records & \citet{Carvalho2025} & 8 & 27 / 817 & 47 / 0 / 1,048 \\
Stellenbosch & Minibus records & \citet{Hull2024} & 4 & 7 / 159 & 10 / 0 / 135 \\
New York City / MAT & Uploaded tracks, mode unresolved & \citet{Lettich2025} & 8 & 28 / 328 & 34 / 0 / 244 \\
Paris / MAT & Uploaded tracks, mode unresolved & \citet{Lettich2025} & 8 & 0 / 138 & 0 / 0 / 103 \\
San Francisco & Taxi records & \citet{Piorkowski2009a,Piorkowski2009b} & 8 & 93 / 1,698 & 101 / 0 / 2,187 \\
Rome & Taxi records & \citet{Bracciale2014} & 8 & 91 / 2,150 & 104 / 0 / 2,761 \\
Brighton / SHL & One participant, Hips phone & \citet{Gjoreski2018} & 8 & 2 / 190 & 4 / 2 / 212 \\
13 cities / 14 sources & Heterogeneous observation systems & --- & 107 & 742 / 13,370 & 1,060 / 11 / 17,592 \\
\bottomrule
\end{tabularx}
}
\caption{Observation systems and main-price scale reversals. All rows use the main prices (L1), one preparation and the cheapest route over three indexes. Windows are nonempty and fully supported, and both Beijing sources count as one city. The MAT rows use the uploaded input tracks of the release, not the enriched outputs described by \citet{Pugliese2025}.}
\label{tab:1}
\end{table*}

\begin{figure*}[!t]
\centering
\includegraphics[width=\linewidth]{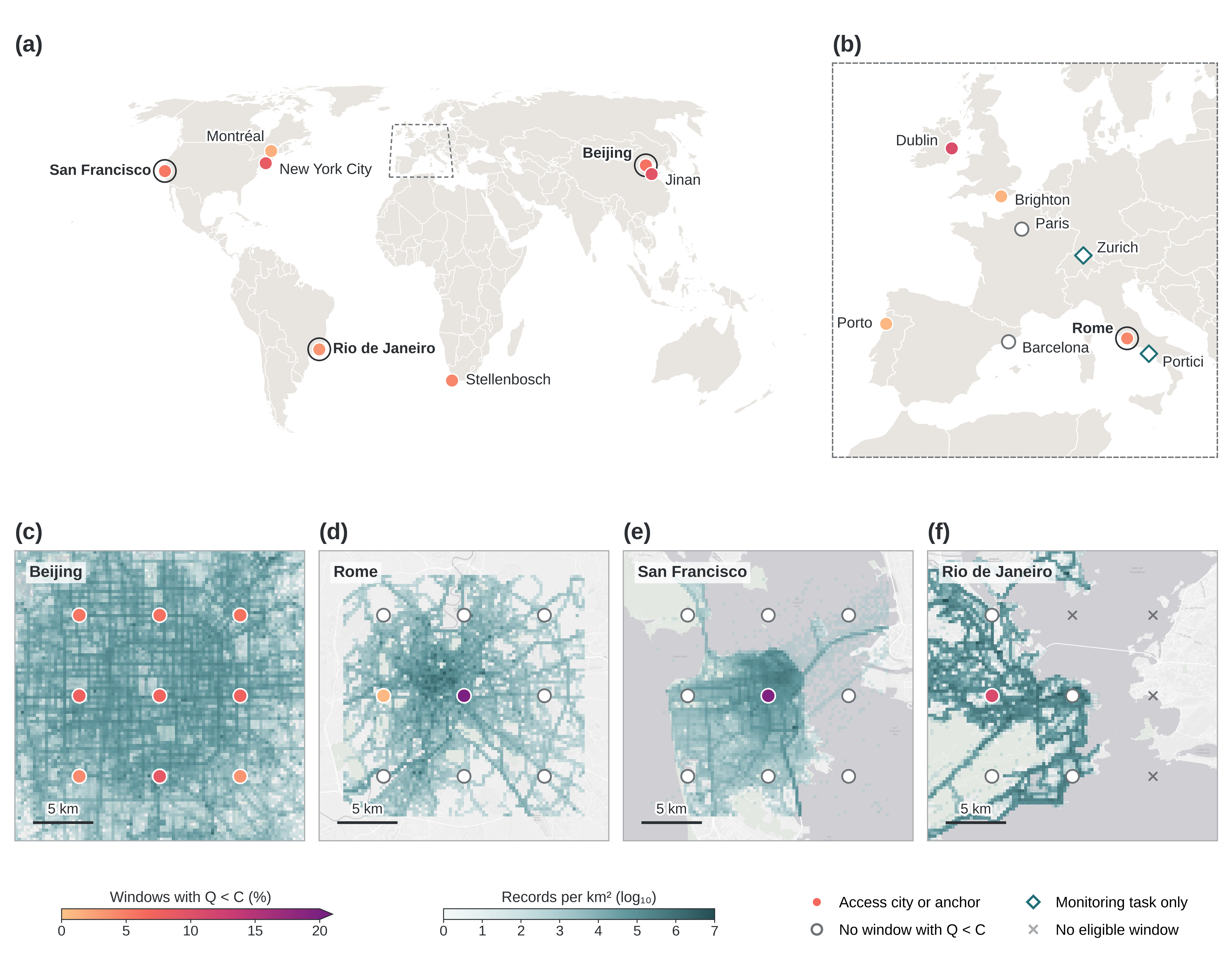}
\caption{Global and city-level locations of the observations. (a) The 13 cities of the access cohort, coloured by the share of supported windows with $Q<C$ under L1. Open circles mark Paris and Barcelona, which have none, and diamonds mark the monitoring-only sources Zurich and Portici. (b) The European cities. (c)--(f) Beijing (T-Drive), Rome, San Francisco and Rio de Janeiro, each 24 km wide around its reference point. Teal shows log$_{10}$ pooled records per km$^{2}$ on 250 m cells. Circles are the nine anchors, coloured by their share of windows with $Q<C$; open circles have eligible windows, but none with $Q<C$, and crosses have no eligible windows. Basemaps from Natural Earth and Esri World Light Gray Canvas (Esri, HERE, Garmin, \textcopyright{} OpenStreetMap contributors and the GIS user community).}
\label{fig:2}
\end{figure*}

A window was a square of full width 250 m, 500 m, 1 km, 2 km, 5 km or 10 km around an anchor, combined with a centred duration of 15 min, 1 h, 6 h or 24 h (Fig.~\ref{fig:1}). Scale here means this physical extent of a window, its full width and its duration, and not map scale or the resolution of the records. Nine anchors and three time centres gave 648 windows per source-day. All of them were registered, meaning fixed before any cost was computed, and each registered window is one query request. The central anchor was a geographic reference point rather than an inferred functional centre, and the four side and four corner anchors lay about 6.7 km and 9.4 km from it. Figure~\ref{fig:2} shows the anchors within the observation coverage of four cities, and Supplementary Fig. S1 shows the other ten sources.

A window was nonempty if it contained at least one eligible record, and fully supported when it lay inside the registered spatial domain and indexing interval. Cost comparisons used nonempty, fully supported windows, which we call supported windows for short. An adjacent-scale pair, or enlargement, increased one extent, the width or the duration, by one step and kept the source, day, anchor, time centre and the other extent fixed. The two windows of a pair are its endpoints, and pairs that share an endpoint are not independent.

\subsection{Two routes for retrieving the same urban window, and their costs}\label{sec:2.2}

Access means retrieving the records of a window into a common output, and an access route is one way of doing so. Both routes follow the current form of quantum range query. \citet{Liu2024a} posed the quantum range query problem, in which the answer is returned as a quantum state rather than as a list, and built the quantum B+ tree (QBT), a hybrid quantum--classical index whose static one-dimensional query time grows with the logarithm of the number of records N but not with the number of answers K. \citet{Li2026} extended this primitive to spatiotemporal trajectories. Their quantum range query (QRQ) descends a Packed R-tree, TB-tree or kd-tree on a classical control plane, reads the slots of each node in superposition from quantum random-access memory \citep{Giovannetti2008} and post-selects the matching records. We call this hybrid quantum-classical route quantum filtering. We keep the QRQ construction but change what is counted. Both routes must return the same state, every logical operation is charged, and the classical comparator is the cheapest of several exact routes. All costs were computed with the open-source library qrq (version 0.2.0; Data and code availability), and Supplementary Methods S5 lists the states, ledger entries and cost terms.

For the records I(W) inside a window W, the common output is

\begin{equation}
\begin{aligned}
I(W) &= \{i:(x_i,y_i,t_i)\in W\}, \\
K &= |I(W)|, \\
|S_1(W)\rangle &= K^{-1/2}\sum_{i\in I(W)}|i\rangle.
\end{aligned}
\end{equation}

Each of the K matching records has equal weight in this state, so the comparison is like for like. The classical-led route finds the matches with a conventional index and then prepares $S_1$ from exactly those records. Its work falls when a whole index block lies inside the window and can be accepted without testing each record, which we call whole-block acceptance. Quantum filtering stops the classical search at the first witness, an index block lying wholly inside the window or a single matching record. It prepares a superposition of the M candidate records at that level of the index, which contain all K matches, and tests the window condition coherently, that is, on the superposition without measuring it. Measuring the resulting flag returns $S_1$ with probability K/M, and a failed attempt is repeated, so the expected number of attempts is M/K \citep{Li2026}. We call K/M the candidate purity and its inverse M/K the candidate inflation. For example, 100 matches among 1,000 candidates need about ten attempts, but after an enlargement, 800 matches among 1,200 candidates need about 1.5, while the classical-led route must find and prepare eight times as many records. An enlargement can therefore make filtering cheaper even though the window holds more records.

A price is the declared charge for one logical operation, and the cost of a route for one window is the sum of these charges over every operation it performs. Costs are therefore counts of priced logical operations, not seconds or currency. Each classical read or test, gate, measurement and reset costs one unit; each coherent lookup costs $\ell$ and each coherent geometry test costs g. The main prices, L1, set $\ell$ = 100 and g = 10,000, and unit prices set $\ell$ = g = 1. The output is prepared once, so the number of independent preparations R is one unless stated otherwise. The two route costs are then

\begin{equation}
\begin{aligned}
C &= A+E+2\ell, \\
Q &= P+\frac{M}{K}H, \\
H &= G+2\ell+g+1+b, \\
b &= \max(1,\lceil\log_2 N\rceil).
\end{aligned}
\end{equation}

Here A is the classical work of the traversal, including any query table, E the gates that prepare $S_1$ from the K known records, P the prefix that filtering pays once, and H the cost of one attempt, with G preparation gates and the reset of a b-qubit record register. Rewriting the filtering cost gives

\begin{equation}
\begin{aligned}
Q &= P+\frac{K}{\Psi}, & \Psi &= \frac{K^2}{MH}, \\
Q &< C \Longleftrightarrow \Psi > \frac{K}{C-P} && (C>P).
\end{aligned}
\end{equation}

$\Psi$ combines the number of matches, the candidate purity and the attempt cost. $\Psi^{*}$ = K/(C-P) is the window's break-even threshold, and $\Psi$ = $\Psi^{*}$ is its break-even line. The relation is an exact accounting condition for the evaluated ledger, not an urban law, and when $C\leq P$ better purity alone cannot make filtering cheaper.

We evaluated the three QRQ indexes, each with node capacity four \citep{Bentley1975,Leutenegger1997,Pfoser2000}. The quantum cost of a window is the cheapest quantum filtering over the three trees, and the classical cost is the cheapest of four exact classical-led variants in each tree,

\begin{equation}
\begin{aligned}
Q(W) &= \min_{T}Q_T(W), \\
C(W) &= \min_{T}\min_{v}C_{T,v}(W), \\
D(W) &= \log_2\frac{Q(W)}{C(W)}.
\end{aligned}
\end{equation}

Here T runs over the trees and v over the classical variants, Q/C is the cost ratio of the window and the sign of D gives the cost ordering of the two routes. The two minima form an envelope of the tested routes. It is offline, because the cheapest tree and variant are chosen after all costs are known, which a planner could not do before running a query. A window is favourable when $Q<C$, that is, when $D<0$. Computational advantage in this paper means only this, a lower declared cost for the same output, and not a measured speed-up on hardware. A pair is a crossing when D changes sign between its endpoints. A forward crossing, with $D>0$ at the smaller window and $D<0$ at the larger one, is a scale reversal, which we also call a forward reversal. A reverse crossing has the opposite signs, and a noncrossing pair keeps the same sign at both endpoints. Scale reversal is therefore defined on these routes and declared prices, not as an urban regularity independent of them.

Three checks asked whether the reversal survives a change of route or price. A fixed Packed R-tree route with a query table served as a narrower classical comparison. Amplitude amplification replaced plain repetition \citep{Brassard2002}, priced with the randomized schedule of \citet{Boyer1998} because K is unknown before a query, as a sensitivity on the selected quantum tree (Supplementary Methods S7). The sealed ledgers, frozen with recorded fingerprints before the analysis, were also repriced exactly at all 45 combinations of five lookup prices (100 to 1) and nine quantum geometry prices (10,000 to 1), with four combinations registered for reporting (Section~\ref{sec:3.3}). Exploratory numbers had already been seen, so the price analysis is a frozen reproducibility analysis rather than an unseen confirmatory test (Supplementary Methods S5).

\subsection{Testing urban backgrounds with mobile monitoring and movement-speed reconstruction}\label{sec:2.3}

We call a window a background when its records are used to estimate a held-out recorded value y*, the target, which is removed from the records before indexing. The background is this study's operational stand-in for the geographic context of UGCoP. With B(W) the eligible records of the window, the estimate and its error are

\begin{equation}
\hat{y}(W)=\frac{1}{|B(W)|}\sum_{r\in B(W)}y_r,\qquad e(W)=|\hat{y}(W)-y^{*}|.
\end{equation}

An enlargement worsens the estimate when e rises from the smaller to the larger window, and reconstruction error is the only measure of a background's analytical suitability used here. Both access routes used the same retained records, and the means were computed classically, so the tasks assess the suitability of a background rather than end-to-end quantum estimation.

Two task families provided targets. Mobile monitoring held out one device per date in Jinan, Zurich and Portici and, for Dublin's single car, each target hour, giving 144, 84, 36 and 192 targets \citep{Maag2018,Hasenfratz2015,DeVito2024a,DeVito2024b}, with backgrounds 500 m to 5 km wide and 15 min to 6 h long. Movement-speed reconstruction held out one unit per date. Before any costing, all 14 sources were screened for entity definitions, time continuity and hold-out support \citep{Zheng2015}, and nine sources with 65 source-days qualified, while the other five were left untested rather than counted as failures. Targets were chosen without looking at costs, empty backgrounds counted as missing estimates rather than zero error, and errors were never pooled across measurements. Hold-out rules, units and the support of every task source are given in Supplementary Methods S2 and Supplementary Table S4.

\subsection{Within-city comparisons of places and their uncertainty}\label{sec:2.4}

Three analyses examine where reversals occur. Across a pair, the change in log $\Psi$ splits exactly into added records, candidate purity and attempt cost,

\begin{equation}
\Delta\ln\Psi=\ln\frac{K_l}{K_s}+\ln\frac{\pi_l}{\pi_s}-\ln\frac{H_l}{H_s},\qquad \pi=\frac{K}{M}.
\end{equation}

Here s and l mark the smaller and larger window. We call the growth of K with window size record accumulation, and the last two terms together index consolidation, because both depend on how the index groups candidate records into blocks. Forward reversals were compared with enlargements that stayed classical-led in the same strata. A classifier that left out one source-day at a time tested whether accumulation and consolidation on other dates of the same source predict reversals, and a permutation of timestamps that kept every full-day answer set unchanged tested whether cost depends only on record counts (Supplementary Methods S3; Supplementary Fig. S2). Geographic summaries kept three denominators: all registered, fully supported, and nonempty fully supported windows.

For the task comparison, each forward crossing was compared with noncrossing enlargements in the same stratum h, defined by task source, expansion direction and extents. The reported contrast is

\begin{equation}
\delta=f-\sum_{h}w(h)\,c(h).
\end{equation}

Here f is the share of forward crossings whose error rose, c(h) the share among noncrossing enlargements in stratum h and w(h) that stratum's share of forward pairs. Intervals are 95\% date-block intervals, the percentiles of 5,000 bootstrap draws that resample whole dates within each source. A contrast was labelled better or worse only if it exceeded five percentage points and its interval excluded zero, and otherwise no information, which does not mean equivalence (Supplementary Methods S6).

\section{Results}\label{sec:3}

The results follow the two decisions in Fig.~\ref{fig:1}. Section~\ref{sec:3.1} shows that the access decision depends on window size, because enlarging a window can reverse which route is cheaper. Section~\ref{sec:3.2} shows that this reversal says nothing reliable about the background decision. Sections 3.3 and 3.4 show that the reversal is not an artefact of pricing and that it occurs where records are dense, not necessarily in the city centre.

\subsection{Enlarging the window triggers scale reversal}\label{sec:3.1}

\begin{figure*}[!t]
\centering
\includegraphics[width=\linewidth]{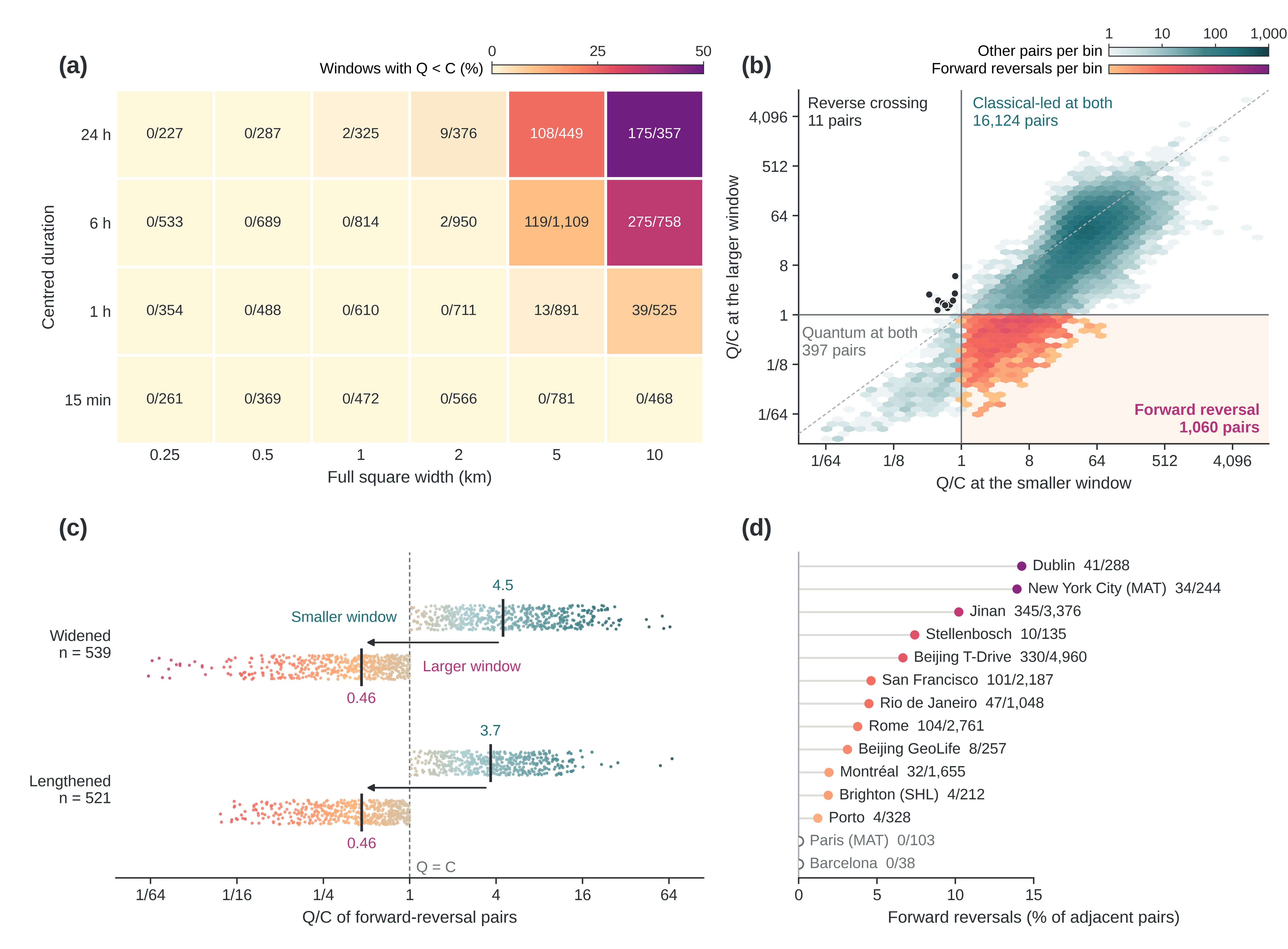}
\caption{Enlarging the window can make quantum filtering the cheaper route. (a) Share of nonempty, fully supported windows with $Q<C$ on the width--duration grid, with counts of favourable and eligible windows. (b) All 17,592 adjacent-scale pairs by Q/C at the smaller and larger window. Warm bins are the 1,060 forward reversals, teal bins are all other pairs and dark points are the 11 reverse crossings. (c) Q/C of forward-reversal pairs before and after widening or lengthening; bars mark medians and the dashed line marks Q = C. (d) Forward reversals as a share of adjacent pairs by source; open circles mark the two sources without any. All panels use the main prices (L1) and one preparation, and overlapping windows are not independent replications.}
\label{fig:3}
\end{figure*}

Enlarging a window can turn quantum filtering from the costlier route into the cheaper one. This happened in 1,060 of the 17,592 adjacent-scale pairs, against only 11 crossings in the opposite direction (Fig.~\ref{fig:3}b), and in 11 of the 13 cities. Paris and Barcelona, which had no forward reversal, remained in the cohort (Table~\ref{tab:1}; Fig.~\ref{fig:3}d). Of the 69,336 registered requests, 46,420 were fully supported and 13,370 were also nonempty, and 742 of these were favourable under L1.

This reversal occurs inside a route that is usually far more expensive. Across all windows the median Q/C was 33.13, yet on forward pairs it fell from about 3.9 before the enlargement to 0.46 after it. Widening and lengthening contributed 539 and 521 pairs, and both medians fell to 0.46 (Fig.~\ref{fig:3}c). What changes is the ordering of the two routes, not a rule that quantum cost falls whenever a window grows.

How the window grows matters as much as how large it becomes. None of the 2,917 nonempty 15 min windows favoured quantum filtering under L1 (median Q/C 44.46; Fig.~\ref{fig:3}a), whereas two of the 5,429 windows no wider than 1 km did, both 24 h Porto windows with ratios near 0.599 and 0.999. Under the main prices a short duration ruled out advantage, but a narrow footprint did not.

The reversal does not depend on one quantum algorithm. Priced amplitude amplification raised favourable windows to 869, forward pairs to 1,211 and reverse pairs to 13, and kept 973 of the 1,060 forward pairs; the other 87 became favourable at both endpoints. The count stayed at 11 of 13 cities, and no 15 min window became favourable (Supplementary Methods S7).

The choice of classical competitor changes where the reversal appears. Against only the fixed Packed R-tree and table-building route, all 13 cities had a forward crossing, compared with 11 against the stronger envelope. A quantum access claim therefore has to name its classical competitor (Section~\ref{sec:4.2}). Scale reversal thus changes which window is cheapest to retrieve, and this is where access cost can enter the choice of an urban background.

\subsection{Cheaper windows are not better backgrounds}\label{sec:3.2}

A window that becomes cheaper to retrieve does not thereby become a better background. If it did, enlargements that cross into lower quantum cost should worsen held-out estimates less often than comparable enlargements that do not cross. Supplementary Table S4 gives, for each task source, the endpoints, the forward crossings and how often error rose or fell, and Barcelona and Stellenbosch for speed and Portici for monitoring had no forward crossing.

\begin{figure*}[!t]
\centering
\includegraphics[width=\linewidth]{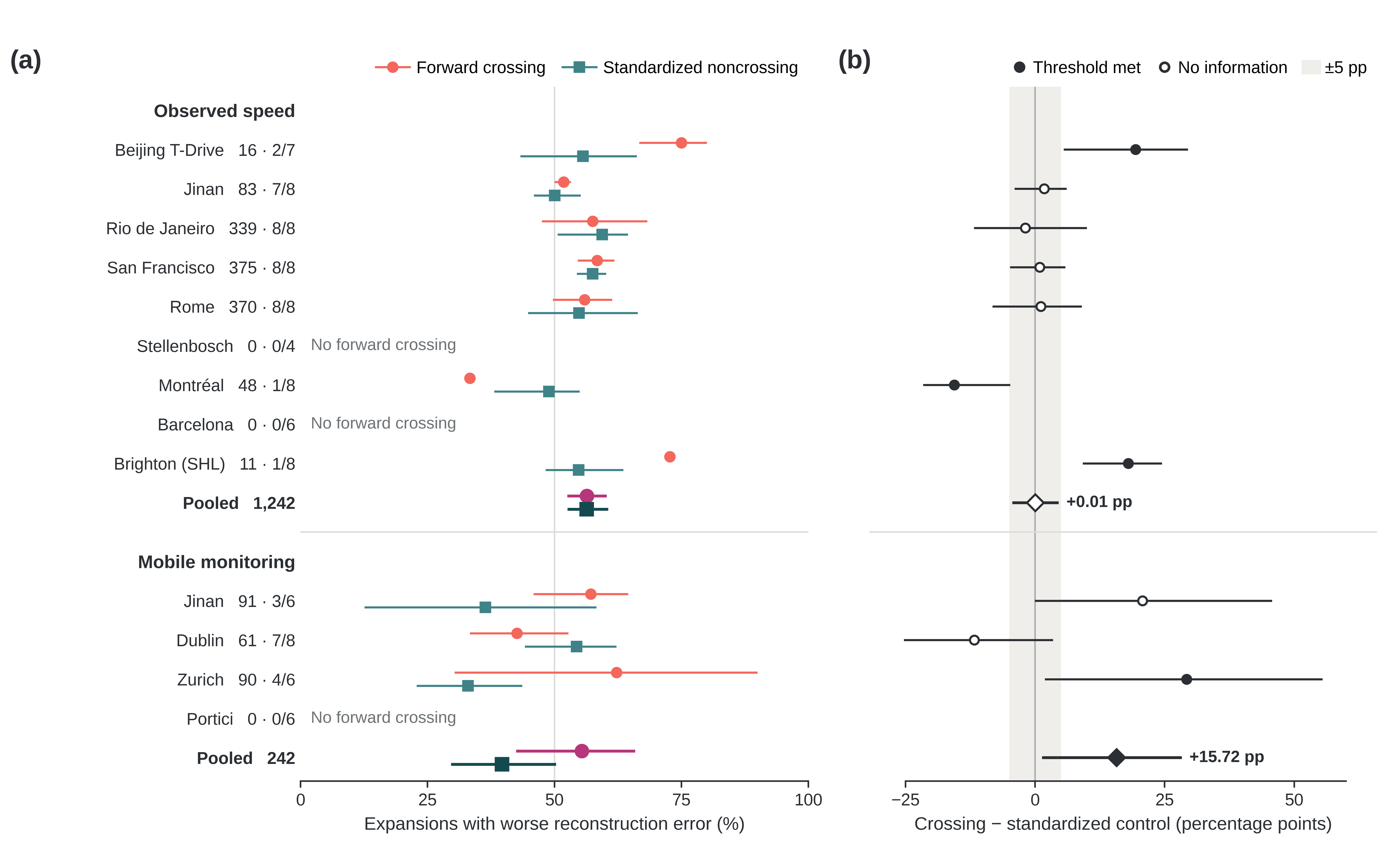}
\caption{Cheaper windows do not reconstruct urban readings better. (a) Share of enlargements with worse reconstruction error among forward crossings and among comparable noncrossing enlargements, with 95\% date-block intervals. Labels give forward pairs and positive/registered dates, where a positive date has at least one forward crossing, and ties are excluded (Supplementary Table S6). (b) Difference between the two shares in percentage points; positive values mean that crossings worsened more often. Filled markers meet the prespecified rule of at least five points with an interval excluding zero, and open markers carry no information, which does not mean equivalence. The band marks $\pm$5 points. Intervals are descriptive and unadjusted for multiplicity. Barcelona, Stellenbosch and Portici have no forward crossing.}
\label{fig:4}
\end{figure*}

For speed reconstruction, the two kinds of enlargement were indistinguishable. Errors worsened in 56.36\% of forward crossings and in 56.35\% of comparable noncrossing enlargements, a difference of 0.01 percentage points with a 95\% date-block interval of -4.42 to 4.55 (Fig.~\ref{fig:4}). This meets the operational ``no information'' label, which neither establishes equivalence nor rules out source-level associations.

For mobile monitoring, crossing went with worse estimates. Errors worsened in 55.37\% of forward crossings against 39.65\% of the comparison, a difference of 15.72 percentage points with an interval of 1.31 to 28.29. The comparison concerns backgrounds and held-out readings, so it does not show that quantum computation caused worse estimates.

No single direction holds across sources (Fig.~\ref{fig:4}b). Dublin monitoring had a contrast of -11.73 percentage points, against +20.74 in Jinan and +29.26 in Zurich. For speed, Montréal had -15.59, while Brighton and T-Drive had +17.99 and +19.40, although their forward pairs came from only one or two positive dates. Sources without forward crossings are shown rather than assigned zero, and all source intervals are in Supplementary Table S6.

The reason lies in what an enlargement adds rather than in how much it adds. In Jinan, extending a 2 km background from 1 h to 6 h raised date-weighted error from 3.814 to 4.527 on the same 127 targets, while at 5 km the paired change was -0.061 (Supplementary Fig. S3), and Dublin had 35 improving and 26 worsening forward pairs. Adding records moves a mean towards the values of the added records, so the effect depends on where those values lie relative to the target (Supplementary Methods S4). A fall in access cost carries no information about that position.

Access cost and background quality therefore move independently. A window can become cheaper to retrieve without becoming a better background, and for monitoring it more often became worse. All 1,484 forward pairs had a comparable noncrossing stratum. The comparison does not name an optimal municipal background, so an evaluation has to justify the background by the task before routes are compared (Section~\ref{sec:4.2}). This mismatch is what makes cost-led context selection a risk.

\subsection{Scale reversal is not an artefact of pricing}\label{sec:3.3}

\begin{figure*}[!t]
\centering
\includegraphics[width=\linewidth]{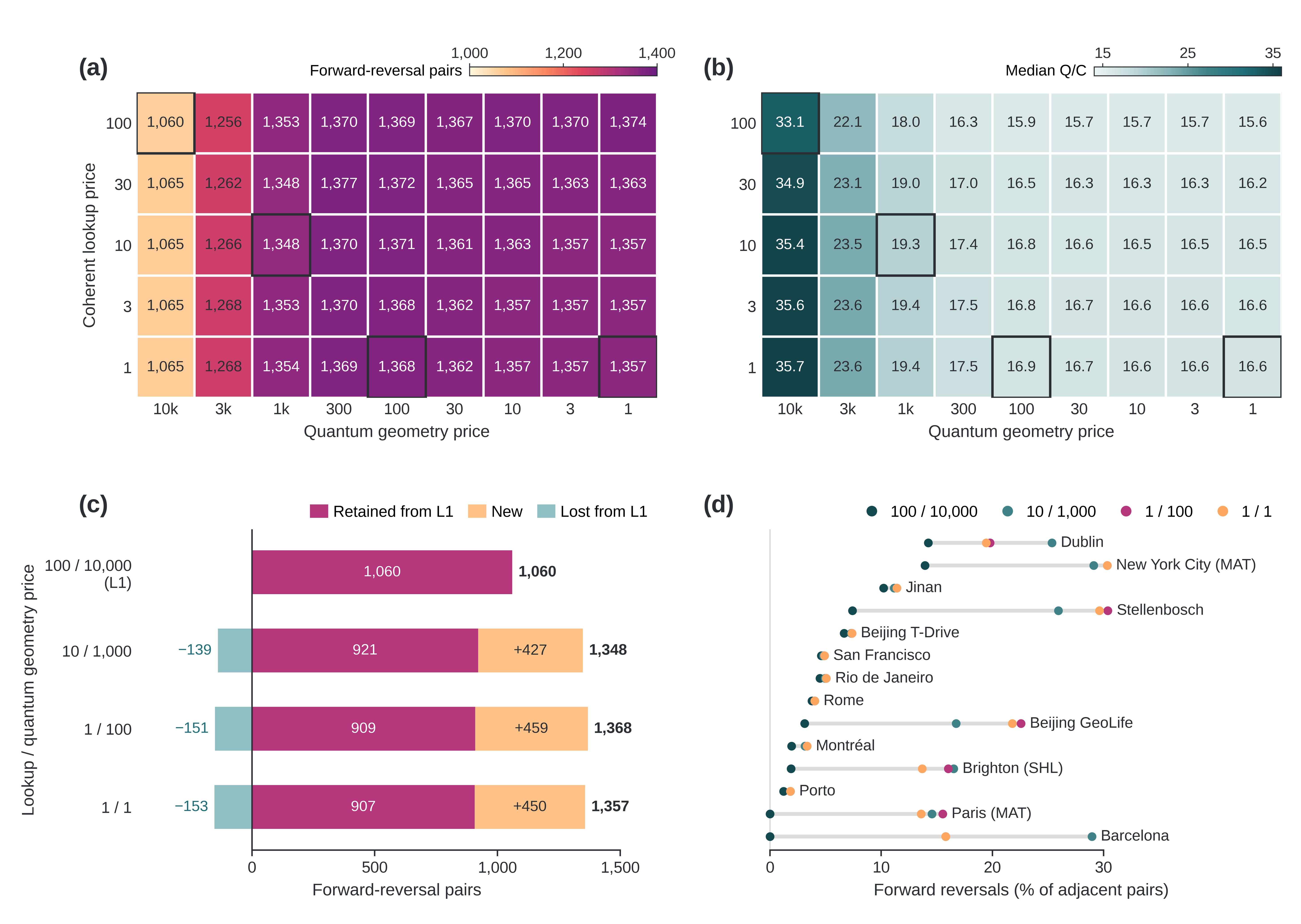}
\caption{Prices move scale reversal but do not remove it. (a) Forward-reversal pairs at each of the 45 combinations of coherent-lookup and quantum-geometry prices; outlined cells are the four reporting points. (b) Median Q/C over the same 13,370 windows, above 15 in every combination. (c) Forward-reversal pairs at the reporting points, split into pairs retained from the main prices (L1), new pairs and L1 pairs lost because the smaller window also became favourable. (d) Forward reversals as a share of adjacent pairs by source at the reporting points; Paris and Barcelona have none under L1 but gain them at lower prices. Classical geometry, gate prices and repetitions are fixed, and the repricing is deterministic.}
\label{fig:5}
\end{figure*}

A natural objection is that scale reversal is produced by the high prices assigned to quantum operations, but every one of the 45 price combinations retained forward reversals, between 1,060 and 1,377 pairs (Fig.~\ref{fig:5}a). From the main prices to unit prices, favourable windows rose from 742 to 1,559 and median Q/C fell from 33.13 to 16.60 (Table~\ref{tab:2}), yet it stayed above 15 in every combination (Fig.~\ref{fig:5}b). High lookup and geometry prices therefore explain part of the quantum route's relative cost but not the existence of the reversal.

\begin{table*}[!t]
\centering
{\footnotesize
\setlength{\tabcolsep}{2pt}
\begin{tabularx}{\linewidth}{>{\hsize=2.526\hsize\raggedright\arraybackslash}X >{\hsize=0.737\hsize\raggedleft\arraybackslash}X >{\hsize=0.632\hsize\raggedleft\arraybackslash}X >{\hsize=0.737\hsize\raggedleft\arraybackslash}X >{\hsize=0.947\hsize\raggedleft\arraybackslash}X >{\hsize=0.421\hsize\raggedleft\arraybackslash}X}
\toprule
\textbf{Lookup / quantum geometry price} & \textbf{$Q<C$ windows} & \textbf{Median Q/C} & \textbf{Forward / reverse} & \textbf{Cities with forward crossings} & \textbf{15 min $Q<C$} \\
\midrule
100 / 10,000 & 742 & 33.13 & 1,060 / 11 & 11 / 13 & 0 \\
10 / 1,000 & 1,253 & 19.29 & 1,348 / 28 & 13 / 13 & 27 \\
1 / 100 & 1,514 & 16.89 & 1,368 / 46 & 13 / 13 & 47 \\
1 / 1 & 1,559 & 16.60 & 1,357 / 49 & 13 / 13 & 49 \\
\bottomrule
\end{tabularx}
}
\caption{Exact repricing of the same main workload. Classical geometry and gate prices, the quantum weight and the number of independent preparations remain one. Each row reselects quantum and classical tree minima. Denominators are 13,370 windows and 17,592 adjacent pairs; the short-duration column uses 2,917 windows. This is a deterministic workload summary, not a hardware forecast.}
\label{tab:2}
\end{table*}

Prices change where reversals appear rather than whether they appear. At unit prices Paris had 14 forward pairs and Barcelona six (Fig.~\ref{fig:5}d), and 49 of the 15 min windows became favourable, so the absence of short favourable windows under L1 is a property of that price schedule. Of the original 1,060 forward pairs, unit prices kept 907, dropped 153 and added 450 (Fig.~\ref{fig:5}c). A dropped crossing can simply mean that the smaller window became favourable too.

Even at unit prices, quantum filtering stays costlier in most windows because it must repeat its preparation. The term (M/K)G made up a median 98.5\% of the quantum route's own cost, the median candidate inflation M/K was 5.68 and the median number of preparation gates per match was 49 (Supplementary Methods S5). These shares describe the quantum route and do not attribute the gap to any property of a city.

Large windows amortize this repeated work, which is why the reversal favours them. Among 1,247 windows with at least 20,000 matches, unit prices made 754 favourable, with median Q/C 0.606. Gate prices, other preparation algorithms and hardware were not varied, so a claim of quantum advantage should report results over a grid of operation prices rather than at a single price (Section~\ref{sec:4.2}).

\subsection{Reversals occur where records are dense, not necessarily in the city centre}\label{sec:3.4}

Scale reversal follows the records a window collects and how the index organizes them, not the city centre as such. The break-even identity reproduces every window's ordering. A window can fail because too few matches leave preparation poorly amortized, because impure candidates or costly address preparation keep the work per success high, or because a very inclusive query lets classical whole-block acceptance win. Neither archive size nor width alone determined the result.

\begin{figure*}[!t]
\centering
\includegraphics[width=\linewidth]{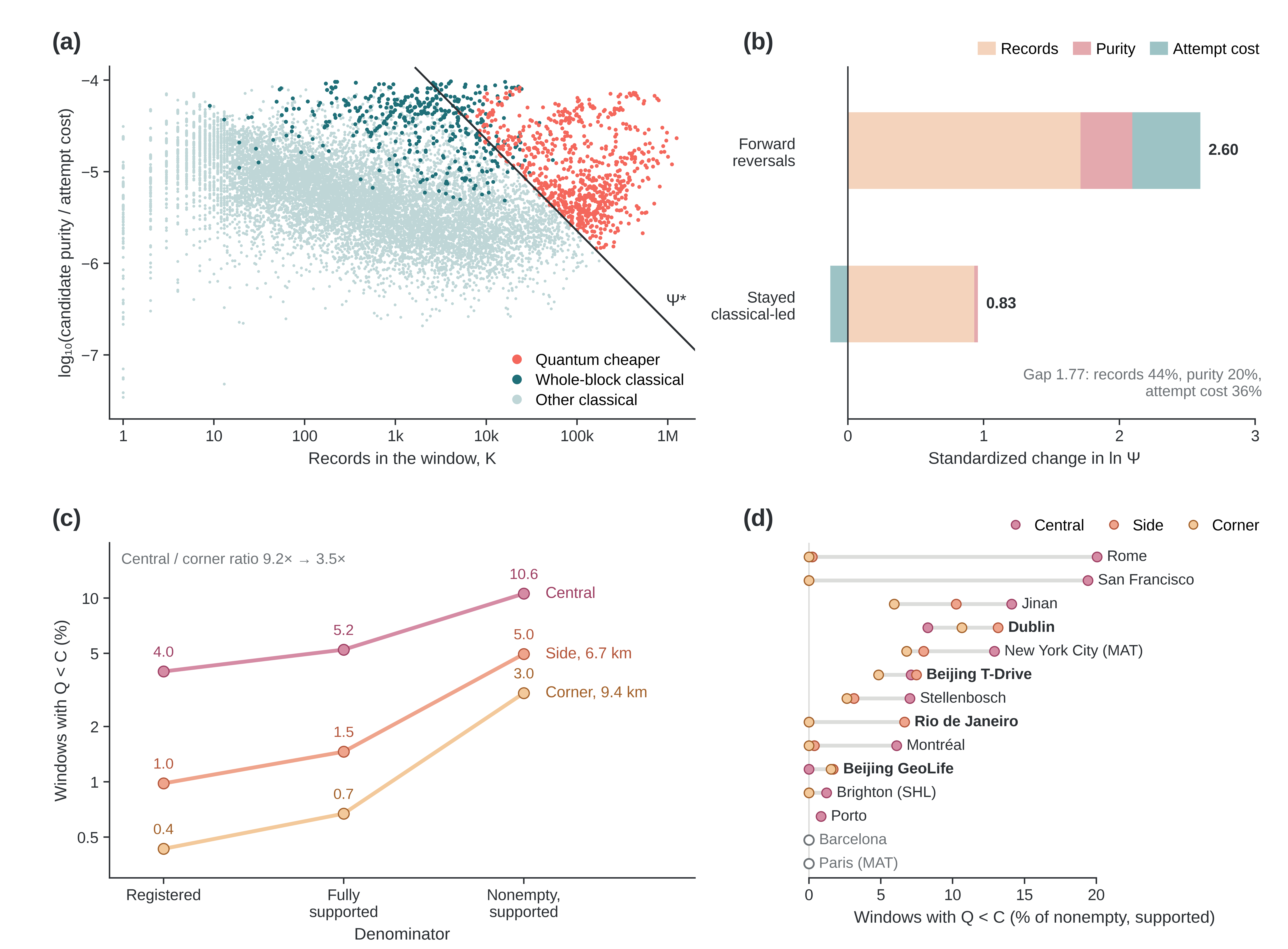}
\caption{Reversals follow record accumulation and index consolidation, not simply the city centre. (a) All 13,370 supported windows by matching records K and by candidate purity per attempt cost. Warm points are the 742 favourable windows, dark teal points the 589 won by classical whole-block acceptance and light teal points the other classical-led windows. The line is the approximate large-window reference $\Psi^{*}$ = 1/4.43. (b) Standardized change in ln $\Psi$ for forward reversals and for enlargements that stay classical-led, split into the three accounting terms of Section 2.4. (c) Shares of favourable windows at central, side and corner anchors under three denominators, on a logarithmic axis. (d) The same shares by source over supported windows; bold names mark sources where a side or corner anchor exceeds the centre, and open circles mark sources without favourable windows. All values are descriptive shares under L1.}
\label{fig:6}
\end{figure*}

A single reference value summarizes the large windows. For $K\geq 20,000$ the classical-led cost per match had a median of 4.43, so their break-even thresholds clustered near $\Psi^{*}=1/4.43\approx 0.226.$ We show this value as an approximate reference rather than an exact threshold (Fig.~\ref{fig:6}a). The median exact threshold across all windows was 0.147, and in 979 windows with $C\leq P$ better purity alone could not overcome the prefix.

The favourable region closes again when a window becomes too inclusive. The reference missed 13 favourable windows and placed 113 classical-led winners on its favourable side, 109 of them won by whole-block acceptance (Fig.~\ref{fig:6}a). Those classical winners typically held about half the day's records, against a median 7.3\% for favourable windows above the line. In Paris and Barcelona every window beyond the reference was already won by whole-block acceptance, so their empty favourable region fits the same identity.

Both more records and better-organized candidates contributed. The standardized increase in log $\Psi$ was 2.60 for forward reversals and 0.83 for enlargements that stayed classical-led. Of this gap, 44\% came from added records, 20\% from purer candidates and 36\% from cheaper attempts (Fig.~\ref{fig:6}b). The last two together are the index consolidation defined in Section~\ref{sec:2.4}, a property of the index rather than of the city, and all three are accounting shares, not causal ones.

Because accumulation recurs at the same place, other dates classified forward crossings better than size alone. Precision and recall moved from 0.46 and 0.38 to 0.68 and 0.64 once local accumulation and consolidation were included, close to 0.71 and 0.64 for the same window on other dates (Supplementary Table S3). The gain was concentrated in large sources, and the same predictors did worse than size alone as a continuous cost model.

Record counts alone did not decide the outcome. Permuting timestamps within 2 km cells left every full-day answer set unchanged but altered the cost ratio in 277 of 279 windows, and seven of them changed sign (Supplementary Fig. S2). The check covers one day and one shuffle per source, so index layout remains a possible explanation.

On the map, favourable windows partly followed where supported observations existed (Fig.~\ref{fig:6}c). Shares were 4.0\%, 1.0\% and 0.4\% for registered central, side and corner windows, and 10.6\%, 5.0\% and 3.0\% among nonempty supported windows. The gradient weakened once empty windows were set aside but remained, including in same-day, same-extent central--peripheral pairs. An empty peripheral request is not a classical success.

The pattern is not a universal city-centre effect (Fig.~\ref{fig:6}d). All 27 favourable Rio windows were off centre; Dublin, GeoLife and, for side anchors, T-Drive favoured the periphery in matched contrasts. Other-date intensity, the mean record count at the same anchor and time on other dates (Supplementary Methods S3), was positively associated with favourable place-times in six of nine evaluable sources, but not in Dublin, GeoLife or Rio. Record-growth slopes, the rate at which K rises with width or duration, differed between individual traces and fleets without revealing any natural scale of movement. Functional land use, population exposure and inequality were not measured. The geography of computational advantage therefore largely follows the geography of recorded observations, which need not match the geography an analysis needs, and evaluations should keep empty and unsupported windows in their denominators (Section~\ref{sec:4.2}).

\section{Discussion}\label{sec:4}

The results separate two judgements that evaluations of urban computing often merge. One concerns the background an analysis needs, the other the cheapest way to retrieve it. We first relate this separation to research on geographic context, then draw out what it means for analysts, infrastructure reviewers and designers of quantum systems, and finally mark what the study does not establish.

\subsection{Choosing an urban background and choosing an access route are separate decisions}\label{sec:4.1}

The same enlargement can make retrieval cheaper while failing the analytical test. The price sweep shows that this tension is not merely the product of an unusually expensive quantum predicate, and the task comparison shows that crossing into lower access cost is not a certificate of analytical quality.

This result gives UGCoP a computational dimension. \citet{Kwan2012} asked whether the context used in an analysis matches the context that influences the outcome, and \citet{Kwan2018} showed how mobility and averaging alter measured environmental exposure. Neither problem concerns computation. Our evidence shows that a computational criterion can now attach to the same choice. When retrieval costs differ across windows, the cheapest window becomes a candidate context for reasons unrelated to the process under study, and computational advantage can thereby become a new source of uncertainty in geographic context. Our tasks do not establish any person's true context, and we did not observe planners choosing windows by cost. The evidence is the mismatch between cost crossings and reconstruction responses.

This source differs from ordinary aggregation effects. Changing a spatial unit can alter a statistical relationship \citep{Fotheringham1991}, and enlarging a reconstruction window can add both support and heterogeneous values. Scale reversal changes which access route looks preferable. These effects can occur together without sharing a cause. The monitoring association is a reason to audit their joint consequences, while the near-zero speed contrast and Dublin's opposite monitoring direction show that no single directional rule applies.

Observation geography also decides where a comparison is possible at all. Empty and unsupported windows belong in an evaluation rather than being dropped silently, yet dense records need not indicate a more representative population or a more important centre. \citet{Gallotti2024} showed that mobility descriptions are sensitive to data characteristics, whereas \citet{Wesolowski2013} found particular Kenyan mobility estimates robust to ownership bias. Our evidence concerns the geography of observed support and cost ordering, not its social distribution.

\subsection{Implications for urban analysis, infrastructure review and quantum system design}\label{sec:4.2}

\begin{figure*}[!t]
\centering
\includegraphics[width=\linewidth]{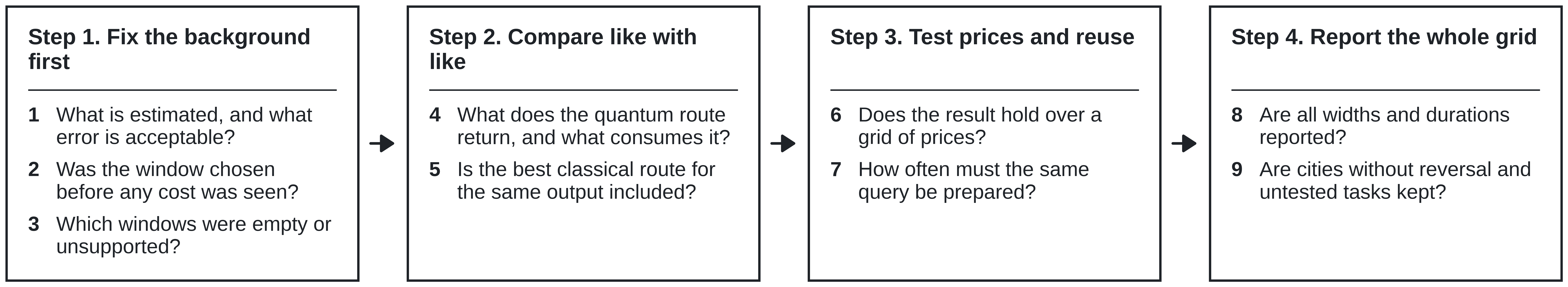}
\caption{Checklist for evaluating a quantum urban data-access claim. The nine questions run in four steps, from fixing the background by the task to reporting every window size and negative result. The evidence behind each question is reported in Sections~\ref{sec:3.1}--\ref{sec:3.4}, and question 7 refers to the separate earlier workload in Supplementary Table S5. The checklist guides reporting and is not a procurement score or an assurance that a service is ready.}
\label{fig:7}
\end{figure*}

Quantum urbanism is a research and infrastructure agenda, not a single algorithm with a single adoption decision \citep{BashirpourBonab2023,Yigitcanlar2025}. The deliverable of this study is therefore an evaluation checklist rather than advice on buying a quantum system. Fig.~\ref{fig:7} turns each measured failure mode into a question that a planning team, a procurement reviewer or a data-governance group can ask when a quantum access claim is presented. The questions run in four steps, which fix the background, compare like with like, test prices and reuse, and report the whole grid.

For urban analysts, the first requirement is to state what the target quantity means and which background is acceptable before any cost result is known. A mobility-derived speed, a monitored concentration and a resident's exposure have different meanings and need different backgrounds. Where computational limits matter, the trade-off between quality, coverage and cost should be reported over the whole grid of window sizes, so that a favourable access ratio cannot stand in for analytical quality.

For infrastructure review, the central question is whether the compared routes deliver the same thing. Our common output makes the two preparations comparable but does not show that a conventional workflow needs a quantum state. If the deliverable is a classical mean, a direct classical aggregate is the essential comparator, and a proposal using a quantum state should name the computation that consumes it \citep{Aaronson2015,Jaques2025}. Repetition matters as much. On a separate earlier workload, preparing the same query 100 times instead of once (R = 100) cut the windows favouring quantum filtering from 260 to 15, because classical results can be reused while each quantum state must be prepared again (Supplementary Table S5).

For governance, evaluations should keep places without data, sources without advantage and tasks that failed qualification. Removing Paris and Barcelona would have hidden a price-dependent boundary, and treating five untested speed sources as zero effects would have hidden their qualification failures. Index organization should also be declared, because spatial distributions shape search performance \citep{Faloutsos1994,Belussi1995} and the consolidation channel found here makes data representation an auditable design choice.

For designers of quantum data access, the results show where the cost lies. At unit prices, repeated state preparation still made up a median 98.5\% of the quantum route's cost, with a median of 5.7 candidates per match. Purer candidate sets, cheaper preparation and reusable outputs would therefore change the comparison more than faster lookups, and they should be judged on backgrounds fixed by a task rather than on the windows where they look best.

The results also indicate where quantum range queries could be useful. Under the main prices, 729 of the 742 favourable windows were 5 km or 10 km wide, none lasted only 15 minutes, and favourable windows clustered where records were dense. At unit prices, 754 of the 1,247 windows with at least 20,000 matches were favourable. Tasks whose justified background is already large and rich in records, such as district-wide or city-wide summaries of mobility or exposure, are therefore where computational advantage and analytical suitability are most likely to coincide. The same reasoning is likely to apply to other accelerated or approximate query engines whose advantage varies with window size.

\subsection{Limitations}\label{sec:4.3}

The main evidence is a reproducible comparison within declared logical prices, existing indexes and a finite family of routes. The price sweep varies two operation prices and leaves gate prices and repetitions fixed, and the amplitude-amplification sensitivity evaluates one priced alternative on a selected tree. QBT's multidimensional access was not implemented under this interface. Neither analysis measures fault-tolerant hardware, data loading, maintenance or a complete application lifecycle, so the remaining preparation cost is specific to the evaluated routes rather than a limit on quantum urban computing.

The explanations also stop short of a natural mobility mechanism. Accumulation and consolidation are recurring properties of the recorded workload and the tested representation. The same-answer intervention covers one day and one shuffle per source, and index-independent descriptors did not reproduce the consolidation benefit. Human regularity, behavioural uncertainty and inferred mobility containers remain distinct concepts \citep{Gonzalez2008,Song2010,Alessandretti2020}. A requested window is not one of these inferred movement scales, and measured predictability itself depends on data scale and processing \citep{Smolak2021}.

Finally, cities, recording systems and periods are confounded. Selected days and regular reference grids do not establish whole-city laws, finite date blocks limit the task intervals, and held-out readings are not independent environmental truth. The task layer does not test a cost-driven selection policy, and source contrasts are not adjusted for multiplicity. These limits leave the central result intact. Enlarging a physical background can reverse same-output access ordering, and that crossing does not consistently identify a better reconstruction background.

\section{Conclusion}\label{sec:5}

In this paper, we rethink the UGCoP by examining the scale reversal phenomenon in spatiotemporal trajectory data using novel hybrid quantum range queries. As a key finding, scale reversal is a property of the evaluated access problem, not a claim that quantum algorithms prefer large cities or coarse analysis. Enlarging a query window reversed the cost ordering of quantum filtering and classical retrieval in 11 of 13 cities, and the reversal survived every tested price combination, although quantum filtering remained costlier in most windows.

The windows that crossed into lower quantum cost were not better backgrounds. They did not improve speed reconstruction and were more often worse for mobile monitoring than comparable enlargements. Where an analysis is placed and how cheaply its records can be retrieved are therefore separate questions, and answering the second can quietly change the first. This is the sense in which computational advantage can become a new source of uncertainty in geographic context.

For quantum urbanism, the implication is critical and practical. Evaluations should fix the background by the task, keep empty windows and negative results, and compare routes that deliver the same output under explicit prices and reuse. Quantum range queries are most promising for tasks that already require large, data-rich windows, where computational advantage and analytical suitability can coincide. The proposed checklist makes these requirements traceable and quantifiable. It serves as a basis for future quantum-based urban applications, not as evidence that an urban service has already been accelerated.

\section{Data and code availability}

The computations were run with the study package scale-reversal, which calls the open-source library qrq (version 0.2.0, MIT licence) for window evaluation, access-route accounting and pricing. qrq is a general library for quantum range queries over spatiotemporal records and contains no study-specific code. From sealed per-tree cost ledgers and task tables, scale-reversal reproduces the window and pair counts, the price sweep (Table~\ref{tab:2}), the amplitude-amplification sensitivity and the reconstruction-task comparison (Fig.~\ref{fig:4}; Supplementary Table S4), and it regenerates the figures from the source tables; the trajectory layers of Fig.~\ref{fig:1} need the Rome taxi records from their provider. The library qrq is available at \url{https://github.com/Liu-Zhihang/qrq}, and the study package scale-reversal is available at \url{https://github.com/Liu-Zhihang/scale-reversal}. Derived tables, cost ledgers and figure source data are in the evidence directory of the scale-reversal repository. Raw trajectory and monitoring records are not redistributed; each source is available from its provider under its own terms (Table~\ref{tab:1}). Basemap data come from Natural Earth (public domain); street data \textcopyright{} OpenStreetMap contributors (ODbL); Esri World Light Gray Canvas for Fig.~\ref{fig:2}.

\section*{CRediT authorship contribution statement}
Zhihang Liu: Conceptualization, Methodology, Software, Formal analysis, Investigation, Validation, Visualization, Writing -- original draft, Writing -- review and editing. Mei-Po Kwan: Supervision, Funding acquisition, Conceptualization, Methodology, Resources, Writing -- review and editing. Jinlin Wu: Conceptualization, Methodology, Software, Formal analysis, Investigation, Validation, Visualization, Writing -- original draft, Writing -- review and editing. Hao Li: Conceptualization, Methodology, Funding acquisition, Writing -- review and editing.

\section*{Declaration of competing interest}
The authors declare that they have no known competing financial interests or personal relationships that could have appeared to influence the work reported in this paper.

\section*{Acknowledgments}
This research was supported by grants from the Hong Kong Research Grants Council (General Research Fund Grant nos.\ 14605920, 14606922, 14603724; Collaborative Research Fund Grant no.\ C4023-20GF; Research Matching Grants RMG 8601219, 601242, 3110151); a grant from the Research Committee on Research Sustainability of Major Research Grants Council Funding Schemes (3133235) of the Chinese University of Hong Kong (CUHK); a grant from the 1+1+1 CUHK--CUHK(SZ)--GDSTC Joint Collaboration Fund (4760974); a grant from the Vice-Chancellor's One-off Discretionary Fund (Smart and Sustainable Cities: City of Commons) (4930787) of CUHK; the Start-Up Grant (SUG) project ``Geospatial Artificial Intelligence for Climate Resilient Urban Environment'' from the National University of Singapore (E-109-00-0036-01); and the project ``Assessing Urban Flood Resilience against Climate Extreme with GeoAI in Southeast Asia,'' funded by the Singapore Ministry of Education Academic Research Fund Tier 1 (A-8004907-00-00).

\bibliographystyle{elsarticle-harv}
\bibliography{references}

\clearpage
\onecolumn
\begin{center}
{\Large Supplementary information\par}
\vskip10pt
{\large Rethinking uncertain geographic context and scale in urban trajectory data through hybrid quantum range queries\par}
\end{center}
\vskip8pt

\setcounter{equation}{0}
\renewcommand{\theequation}{S\arabic{equation}}

This document provides the Supplementary Information for the article ``Rethinking uncertain geographic context and scale in urban trajectory data through hybrid quantum range queries''. Works cited here are listed in the reference list of the main article.

\FloatBarrier
\section*{S1. Support-adjusted observation geography}

The registered workload contains 69,336 requests over 107 source-days. A request is fully supported when it lies within the registered spatial domain and indexing interval, and nonempty when it also holds at least one eligible point. Unsupported and empty requests are neither assigned zero cost nor counted as classical wins. Each source keeps its own qualified clock and indexing day.

Figure S1 uses the same registration and point packages as Main Figures 1 and 2. Density grids pool registered dates within $\pm$12 km of each reference point on 250 m cells for fleets and 1 km cells for personal or app sources, without interpolation, and individual paths are not drawn.

\begin{figure}[H]
\centering
\renewcommand{\thefigure}{S1}
\includegraphics[width=\linewidth]{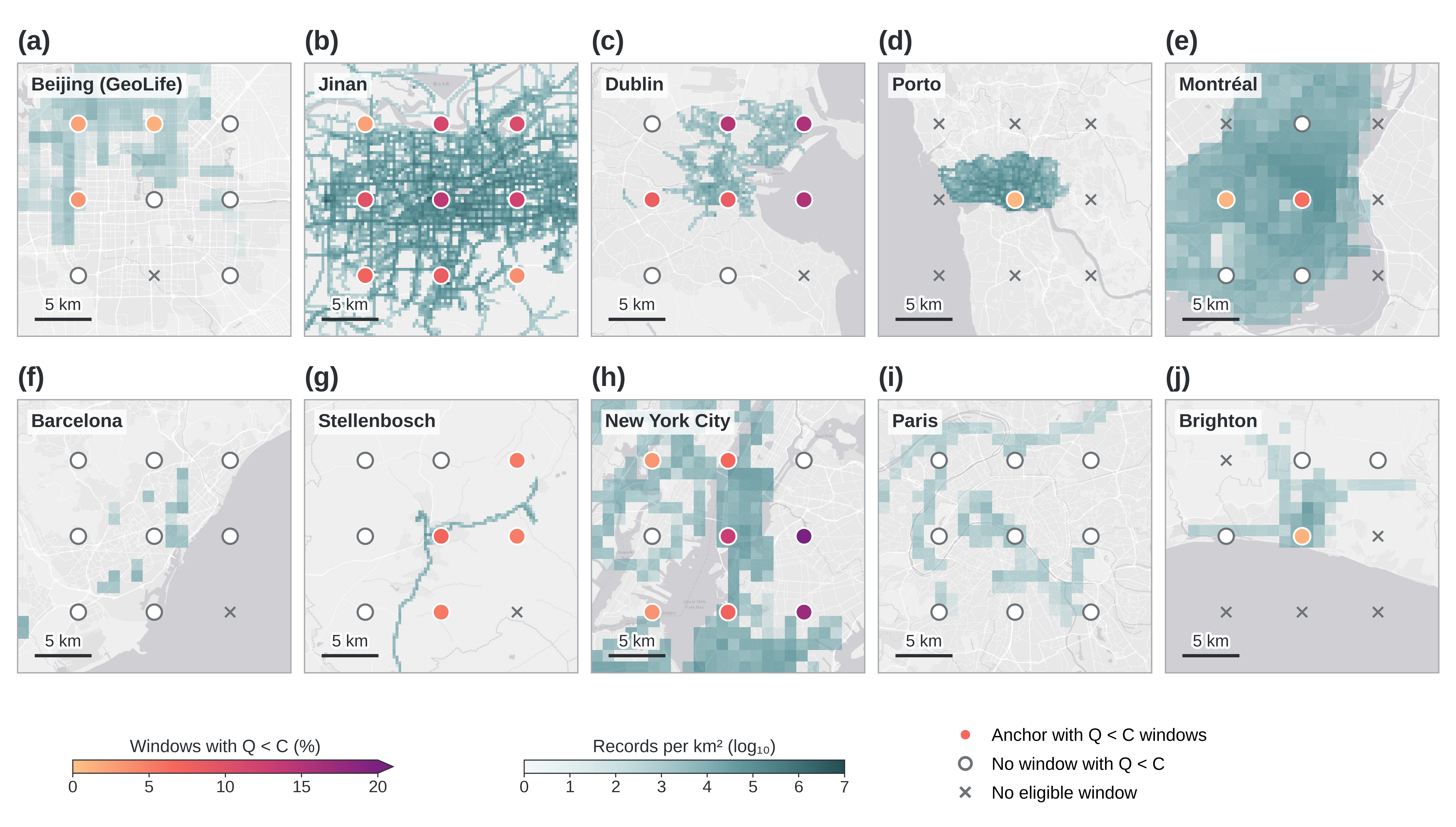}
\caption{Observation coverage of the ten sources not enlarged in Figure 2. Layers, extent, colours and symbols are as in Figure 2(c)--(f). Each panel is 24 km wide around the reference point, and every nonempty cell is shown. Barcelona's thin layer reflects its small record count of 23,676 records over eight dates. Trip or file proxies are not necessarily distinct people. Basemap from Esri World Light Gray Canvas (Esri, HERE, Garmin, \textcopyright{} OpenStreetMap contributors and the GIS user community).}
\label{fig:S1}
\end{figure}

\begin{table}[H]
\centering
\renewcommand{\thetable}{S1a}
{\scriptsize
\setlength{\tabcolsep}{2pt}
\begin{tabularx}{\linewidth}{>{\hsize=0.955\hsize\raggedright\arraybackslash}X >{\hsize=1.194\hsize\raggedleft\arraybackslash}X >{\hsize=1.075\hsize\raggedleft\arraybackslash}X >{\hsize=1.075\hsize\raggedleft\arraybackslash}X >{\hsize=0.478\hsize\raggedleft\arraybackslash}X >{\hsize=1.194\hsize\raggedleft\arraybackslash}X >{\hsize=1.075\hsize\raggedleft\arraybackslash}X >{\hsize=0.954\hsize\raggedleft\arraybackslash}X}
\toprule
\textbf{Anchor} & \textbf{Registered} & \textbf{Fully supported} & \textbf{Nonempty supported} & \textbf{$Q<C$} & \textbf{Per registered} & \textbf{Per supported} & \textbf{Per nonempty} \\
\midrule
Central & 7,704 & 5,860 & 2,905 & 307 & 3.98\% & 5.24\% & 10.57\% \\
Side & 30,816 & 20,720 & 6,091 & 302 & 0.98\% & 1.46\% & 4.96\% \\
Corner & 30,816 & 19,840 & 4,374 & 133 & 0.43\% & 0.67\% & 3.04\% \\
Total & 69,336 & 46,420 & 13,370 & 742 & --- & --- & --- \\
\bottomrule
\end{tabularx}
}
\caption{Three denominators, one favourable-window numerator. }
\label{tab:S1a}
\end{table}

The central/corner ratio falls from 9.23 to 3.48 when the denominator is restricted to nonempty supported windows. Side and corner anchors lie about 6.7 and 9.4 km from the reference anchor, which is not a measured functional centre.

\begin{table}[H]
\centering
\renewcommand{\thetable}{S1b}
{\footnotesize
\setlength{\tabcolsep}{2pt}
\begin{tabularx}{\linewidth}{>{\hsize=1.680\hsize\raggedright\arraybackslash}X >{\hsize=0.960\hsize\raggedleft\arraybackslash}X >{\hsize=0.840\hsize\raggedleft\arraybackslash}X >{\hsize=1.200\hsize\raggedleft\arraybackslash}X >{\hsize=0.480\hsize\raggedleft\arraybackslash}X >{\hsize=0.840\hsize\raggedleft\arraybackslash}X}
\toprule
\textbf{Comparison} & \textbf{Eligible pairs} & \textbf{Only central $Q<C$} & \textbf{Only peripheral $Q<C$} & \textbf{Both} & \textbf{Neither} \\
\midrule
Central--side & 5,557 & 486 & 32 & 242 & 4,797 \\
Central--corner & 4,138 & 550 & 11 & 120 & 3,457 \\
\bottomrule
\end{tabularx}
}
\caption{Same-source-day, same-extent anchor comparisons. }
\label{tab:S1b}
\end{table}

A central endpoint may pair with several anchors. Net central-only counts are positive, negative or zero on 39, 12 and 56 registered dates for central--side pairs and on 44, 6 and 57 dates for central--corner pairs. Dublin and GeoLife have negative pooled central--peripheral contrasts, T-Drive has a negative central--side contrast, and Rio's 27 favourable windows are all off centre. Porto has no comparable peripheral window. These are descriptive counts, not independent replications.

\FloatBarrier
\section*{S2. Source identities, citations and task admission}

\begin{table}[H]
\centering
\renewcommand{\thetable}{S2}
{\scriptsize
\setlength{\tabcolsep}{2pt}
\begin{tabularx}{\linewidth}{>{\hsize=0.571\hsize\raggedright\arraybackslash}X >{\hsize=1.143\hsize\raggedright\arraybackslash}X >{\hsize=1.143\hsize\raggedright\arraybackslash}X >{\hsize=1.143\hsize\raggedright\arraybackslash}X}
\toprule
\textbf{Source} & \textbf{Access days / speed days} & \textbf{Source citation and release} & \textbf{Task meaning or exclusion} \\
\midrule
Beijing T-Drive & 7 / 7 & \citet{Yuan2010}, public one-week sample & Taxi ID; the full release is not all Beijing travel. \\
Beijing GeoLife & 8 / not costed & \citet{Zheng2009}, Geolife Trajectories 1.3 & Personal GPS; file boundaries not reconciled for speed. \\
Jinan & 8 / 8 & \citet{JinanEcologyandEnvironmentBureau2025}, 2022 records & Device proxy; monitoring uses six completed join days. \\
Dublin & 8 / not costed & \citet{Aclima2022}, Measurements product & One monitoring car; no speed task; monitoring holds out an hour. \\
Porto & 8 / not costed & \citet{UCIMachineLearningRepository2015}, dataset 339 & Taxi-trip polylines at 15 s; task gates unresolved. \\
Montréal & 8 / 8 & \citet{VilledeMontreal2017}, MTL Trajet & Privacy-trimmed multi-mode trips, not persons. \\
Barcelona & 8 / 6 & \citet{Larroya2023}, Beepath & School walking journeys; two dates lack task support. \\
Rio de Janeiro & 8 / 8 & \citet{Carvalho2025}, Carioca mobility source & Bus ID; bus positions are not passenger trajectories. \\
Stellenbosch & 4 / 4 & \citet{Hull2024}, 1Hz GPS Tracking Data, version 3 & Minibus trip files; vehicle identity not established. \\
New York City & 8 / not costed & \citet{Lettich2025}, MAT release v3 & Uploaded track input; adjacent-time gate fails. \\
Paris & 8 / not costed & Same MAT release & Entity and travel-mode semantics unresolved for speed. \\
San Francisco & 8 / 8 & \citet{Piorkowski2009a}, CRAWDAD epfl/mobility & Taxi-file proxy. \\
Rome & 8 / 8 & \citet{Bracciale2014}, CRAWDAD roma/taxi & Driver proxy, not independently verified vehicle ID. \\
Brighton & 8 / 8 & \citet{Gjoreski2018}, SHL & One participant and Hips phone placement; buffered hour hold-out. \\
Zurich & monitoring only / not screened & \citet{Maag2018}, OpenSense Zurich & Six monitoring days, tram-device hold-out, UFP. \\
Portici & monitoring only / not screened & \citet{DeVito2024a}, AirHeritage datalake & Six monitoring days, device hold-out, preselected AE PM2.5. \\
\bottomrule
\end{tabularx}
}
\caption{Different observation systems and analytical roles. }
\label{tab:S2}
\end{table}

The MAT resource paper is a preprint \citep{Pugliese2025} whose enriched outputs are not the registered tracks. \citet{Piorkowski2009b} describe the network model that accompanies the San Francisco data, and the Porto citation is the institutional catalogue record. \citet{Hasenfratz2015} and \citet{DeVito2024b} are sensing precedents, not a validation of this held-out estimator.

Jinan's six monitoring dates are 2022-01-22, 03-07, 04-20, 06-03, 07-22 and 09-12 as UTC indexing days, completed in turn within a bounded precheck rather than sampled by season. Positions were joined to PM2.5 by canonical member ordinals. Of 16,404,524 joined points, 15,677,743 remained after the task mask. Devices were selected with seed 20260920 without inspecting costs, giving up to 24 targets per date and 144 in total. Only finite, nonnegative readings entered the task, and errors stay in the native units of the source \citep{JinanEcologyandEnvironmentBureau2025}.

Dublin has one monitoring vehicle, and each target hour is excluded together with 600 s on either side, giving 192 targets. Zurich and Portici each hold out one device per date, giving 84 and 36 targets. Monitoring backgrounds cross widths of 500 m, 2 km and 5 km with durations of 15 min, 1 h and 6 h, and Dublin uses the three widths at 6 h. Units are µg/m$^{3}$ for Dublin and Portici, whose registered AE PM2.5 channel is used, and particles/cm$^{3}$ for Zurich UFP. Masks are fixed for each target comparison and precede indexing. Windows may not clip the registered domain or borrow records from another day. Zurich and Portici pairs use the corrected aggregation in the deposited tables.

The speed gate required at least half of the same-entity adjacent intervals to be positive and at most 300 s. Speeds use the planar displacement to the next record of the same entity, keep zero and exclude values above 50 m/s, and their errors are in m/s. Targets were drawn with seed 20260923, one eligible unit per date and up to 24 targets over six-hour blocks, and the whole unit was removed from the background. Brighton, with one participant, holds out an hour with buffers instead, and its exclusion also removes predecessor records whose successor falls in the held-out hour or buffer. Excluded sources remain in the access cohort.

\FloatBarrier
\section*{S3. Resource identity, local prediction and representation sensitivity}

With purity $\pi=K/M$, $\Psi=K\pi/H$ and $Q=P+K/\Psi$ (main text, Section 2.2). Because $\Psi$ contains the cost terms, its association with the ordering is not separate evidence of a mechanism, and changing the selected tree changes every term. The large-window reference in the main text is the reciprocal of median C/K for $K\geq 20,000$.

For each adjacent pair, $\Delta\ln\Psi=\ln(K_l/K_s)+\ln(\pi_l/\pi_s)-\ln(H_l/H_s)$. Forward pairs were compared with enlargements that stayed classical-led. Within each expansion axis, the smaller-window distance $\ln(\Psi^{*}/\Psi_s)$ was split at quintiles of the forward distribution, with the end cut points extended by 10$^{-12}$. A stratum entered only when both groups were present, and means were standardized by forward-pair counts, so the components sum to the total difference. This is stratified resource accounting, not mediation or causal attribution.

The classifier used 106 leave-one-source-day-out folds. Predictors, calibration and cutoffs used only other dates of the same source, and the test-day index size N was available metadata. Size-only prediction used mean D for the same width and duration, and same-window prediction used the same anchor, time and extent on other dates. Accumulation predicted log K locally and $\log(\pi/H)$ from its source-level relation to log K, while accumulation plus consolidation predicted both locally, falling back to source-wide relations where local data were thin. The saturation cutoff maximized training F1 over 0.05, 0.10, …, 0.60, and all folds selected 0.45, with reference estimates of 0.2254--0.2266. This is within-source temporal validation, not leave-city forecasting.

\begin{table}[H]
\centering
\renewcommand{\thetable}{S3}
{\footnotesize
\setlength{\tabcolsep}{2pt}
\begin{tabularx}{\linewidth}{>{\hsize=1.950\hsize\raggedright\arraybackslash}X >{\hsize=0.600\hsize\raggedleft\arraybackslash}X >{\hsize=0.600\hsize\raggedleft\arraybackslash}X >{\hsize=0.600\hsize\raggedleft\arraybackslash}X >{\hsize=1.350\hsize\raggedleft\arraybackslash}X >{\hsize=0.900\hsize\raggedleft\arraybackslash}X}
\toprule
\textbf{Model} & \textbf{TP} & \textbf{FP} & \textbf{FN} & \textbf{Precision} & \textbf{Recall} \\
\midrule
Size only & 408 & 482 & 652 & 0.458 & 0.385 \\
Accumulation & 359 & 252 & 701 & 0.588 & 0.339 \\
Accumulation + consolidation & 674 & 312 & 386 & 0.684 & 0.636 \\
Same window on other dates & 677 & 281 & 383 & 0.707 & 0.639 \\
\bottomrule
\end{tabularx}
}
\caption{Classification and continuous prediction. }
\label{tab:S3}
\end{table}

False positives are additional predictions, not a subset of the 1,060 observed forward pairs, and the same-window control is not a theoretical upper bound. A training regression of D on log $\Psi$, K/N and their interaction gave date-weighted test errors of about 1.44 and 1.43 for the two accumulation models against 1.10 for size only, so classification improved without better continuous prediction.

Other-date intensity was the mean log K at an anchor and time in nonempty 2 km $\times$ 1 h windows, grouped into within-source quintiles. Six of the nine evaluable positive sources showed a positive association with favourable place-times, and Dublin, GeoLife and Rio showed negative ones. Growth slopes regressed log K on log width at fixed duration, or on log duration at fixed width, with at least three extents and $K/N<0.5$. They describe recorded accumulation, not natural mobility containers or city scaling laws.

\begin{figure}[H]
\centering
\renewcommand{\thefigure}{S2}
\includegraphics[width=\linewidth]{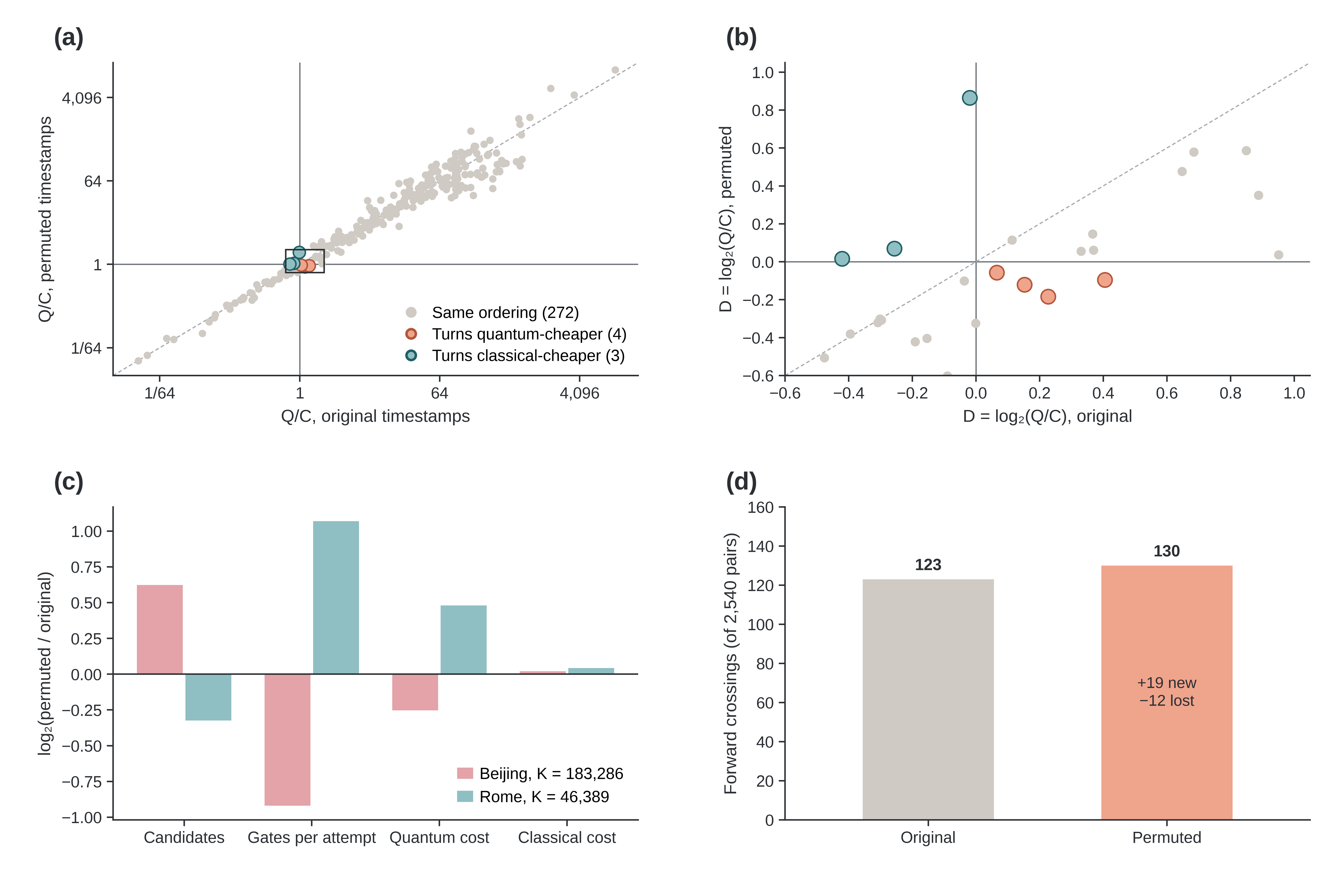}
\caption{The same-answer intervention. One day and one timestamp permutation within 2 km cells per source, under fixed Packed R-tree routes with a table, leave every full-day answer set unchanged. (a) Q/C before and after the permutation for the 279 windows, of which 277 change D, four towards quantum filtering and three towards classical-led preparation. (b) Enlargement of the box in (a). (c) Changes in candidates, gates per attempt and both costs for one Beijing and one Rome sign change. (d) Forward crossings among the 2,540 pairs with both ends nonempty, of which 19 appear and 12 disappear. The check shows sensitivity of the tested representation and does not separate travel organization from index layout.}
\label{fig:S2}
\end{figure}

\FloatBarrier
\section*{S4. Reconstruction contrasts and their scope}

Both endpoints of an error contrast must have nonempty support. Each exclusion mask has its own index and ledger shared by the two routes, and unmasked costs are not substitutes. Errors concern recorded measurements.

\begin{table}[H]
\centering
\renewcommand{\thetable}{S4}
{\scriptsize
\setlength{\tabcolsep}{2pt}
\begin{tabularx}{\linewidth}{>{\hsize=1.264\hsize\raggedright\arraybackslash}X >{\hsize=2.042\hsize\raggedright\arraybackslash}X >{\hsize=0.389\hsize\raggedleft\arraybackslash}X >{\hsize=0.972\hsize\raggedleft\arraybackslash}X >{\hsize=0.875\hsize\raggedleft\arraybackslash}X >{\hsize=0.972\hsize\raggedleft\arraybackslash}X >{\hsize=0.486\hsize\raggedleft\arraybackslash}X}
\toprule
\textbf{Task / source} & \textbf{Target; held-out unit} & \textbf{Days} & \textbf{Nonempty / registered endpoints} & \textbf{$Q<C$ endpoints} & \textbf{F / R / registered pairs} & \textbf{Error up / down on F} \\
\midrule
Monitoring / Jinan & PM2.5; device & 6 & 1,097 / 1,296 & 46 & 91 / 0 / 1,728 & 52 / 39 \\
Monitoring / Dublin & PM2.5; hour block & 8 & 414 / 576 & 69 & 61 / 19 / 384 & 26 / 35 \\
Monitoring / Zurich & UFP; device & 6 & 501 / 756 & 45 & 90 / 0 / 1,008 & 56 / 34 \\
Monitoring / Portici & PM2.5 AE; device & 6 & 168 / 324 & 0 & 0 / 0 / 432 & --- \\
Monitoring total & Distinct recorded quantities & 26 & 2,180 / 2,952 & 160 & 242 / 19 / 3,552 & 134 / 108 \\
Speed / Beijing T-Drive & Displacement speed; taxi ID & 7 & 1,122 / 1,197 & 8 (AA 17) & 16 / 0 / 1,596 & 12 / 4 \\
Speed / Jinan & Displacement speed; device ID & 8 & 1,384 / 1,728 & 42 (AA 63) & 83 / 0 / 2,304 & 43 / 40 \\
Speed / Rio & Displacement speed; bus ID & 8 & 1,721 / 1,728 & 326 (AA 362) & 339 / 12 / 2,304 & 195 / 144 \\
Speed / San Francisco & Displacement speed; taxi file & 8 & 1,716 / 1,728 & 225 (AA 273) & 375 / 0 / 2,304 & 219 / 156 \\
Speed / Rome & Displacement speed; driver proxy & 8 & 1,600 / 1,728 & 248 (AA 282) & 370 / 0 / 2,304 & 207 / 163 \\
Speed / Stellenbosch & Displacement speed; trip file & 4 & 558 / 864 & 0 (AA 0) & 0 / 0 / 1,152 & --- \\
Speed / Montréal & Displacement speed; trimmed trip & 8 & 918 / 1,017 & 24 (AA 50) & 48 / 0 / 1,356 & 16 / 32 \\
Speed / Barcelona & Displacement speed; walking file & 6 & 919 / 1,296 & 0 (AA 0) & 0 / 0 / 1,728 & --- \\
Speed / Brighton & Displacement speed; hour block & 8 & 408 / 576 & 15 (AA 15) & 11 / 2 / 384 & 8 / 3 \\
Speed total & Source-specific quantities & 65 & 10,346 / 11,862 & 888 (AA 1,062) & 1,242 / 14 / 15,432 & 700 / 542 \\
\bottomrule
\end{tabularx}
}
\caption{Task-specific support, access ordering and reconstruction response. Monitoring and speed use different targets and hold-outs, and their error magnitudes are never pooled. F/R denotes forward and reverse crossings. Error directions need both endpoints supported, while the pair column counts all registered pairs. AA is the alternative quantum envelope that includes priced amplitude amplification. Supported pairs number 12,912 for speed and 2,379 for monitoring, and Jinan PM2.5 keeps its native units.}
\label{tab:S4}
\end{table}

Date-weighted contrasts average target differences within each date and then weight dates equally. The Jinan 2 km, 1 h to 6 h result uses the same 127 targets, from 3.814 to 4.527, rather than the unpaired 140-target 6 h error of 4.726. At 5 km the paired change is -0.061 on 143 targets.

For a nested background with a fixed mask, let $\mu_s$ be the original mean, $\mu_a$ the mean of the added observations, $\alpha$ their share of the enlarged set and y the held-out value. Then $\mu_l=\mu_s+\alpha(\mu_a-\mu_s)$, and the squared-error change is $2\alpha(\mu_s-y)(\mu_a-\mu_s)+\alpha^{2}(\mu_a-\mu_s)^{2}$. The identity shows why counts alone do not fix the direction of the error change. It does not separate calibration from environmental variation or identify a behavioural cause.

\begin{figure}[H]
\centering
\renewcommand{\thefigure}{S3}
\includegraphics[width=\linewidth]{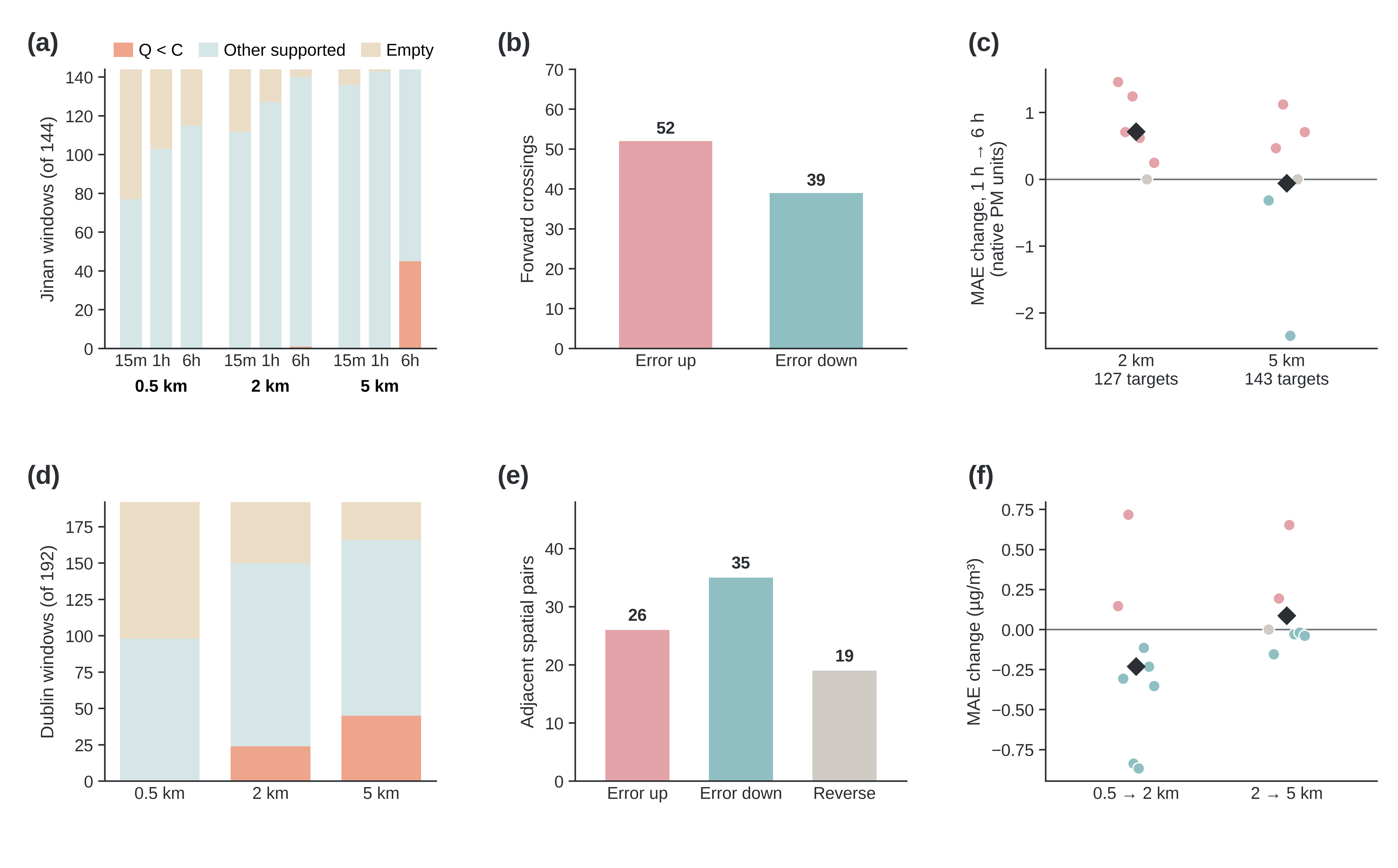}
\caption{Jinan and Dublin monitoring contrasts. (a) Jinan windows per extent among 144 device hold-out targets, split into $Q<C$, other supported and empty. (b) Jinan forward crossings with error up or down. (c) Date-level change in mean absolute error when a 2 km or 5 km background is extended from 1 h to 6 h, with rose for worse, teal for better and diamonds for date means. (d)--(f) The same for Dublin at 6 h with widenings from 0.5 to 2 km and 2 to 5 km. Jinan keeps native PM units and Dublin is in µg/m$^{3}$.}
\label{fig:S3}
\end{figure}

\FloatBarrier
\section*{S5. Cost ledger, exact repricing and the separate repetition workload}

The ledger follows the QRQ construction of \citet{Li2026}. Quantum filtering reads the physical slots of each node, including empty padding slots, in superposition, and keeps an attempt only when a measured flag marks a match. With F(W) the M candidate records at the level of the first witness, it prepares and tests

\begin{equation}
|F\rangle=M^{-1/2}\sum_{j\in F(W)}|j\rangle,\qquad \mathcal{O}_W|j\rangle|0\rangle=|j\rangle|\mathbf{1}[j\in I(W)]\rangle.
\end{equation}

The number of attempts is geometric with mean M/K. The ledger charges one unit for each classical node read, slot read, metadata item and classical geometry test, and for each preparation gate, measurement and reset, $\ell$ for each coherent lookup and g for each coherent geometry test, and quantum operations carry unit weight. In the classical cost C, E prepares $S_1$ from the K known records with two coherent lookups. In the filtering cost Q, the prefix P is the search for the first witness plus the terms paid once, and the attempt cost H covers preparing the candidate superposition with G gates, two coherent lookups, one coherent window test, one measurement of the flag and the reset of a b-qubit record register. The four classical-led variants in each tree process blocks or enumerate records, with or without a query-specific table charged at four units per match.

The five lookup prices are 100, 30, 10, 3 and 1, and the nine quantum geometry prices run from 10,000 down to 1. The four registered reporting combinations of lookup and geometry prices are 100 and 10,000, 10 and 1,000, 1 and 100, and 1 and 1. The 45 combinations were fixed before formal implementation, after exploratory numbers were known. The analysis reprices the sealed per-tree endpoints without new observations or trees and reselects both minima at every combination. Let $b=\max(1,\lceil\log_2 N\rceil)$, G be the preparation gates per attempt and $P_0=\mathrm{prefix}-200+b$. With lookup price $\ell$ and quantum geometry price g, the repriced filtering cost is

\begin{equation}
Q(\ell,g)=P_0+(M/K)(G+2\ell+g+1+b)+2\ell-b.
\end{equation}

The saved minimum classical cost within a tree changes exactly by $2(\ell-100)$, because each classical variant has two lookups. Gate and repetition changes cannot be reconstructed from these minima, because alternative classical decompositions were not saved, so they were not scanned. All baseline windows and pairs, and Brighton's 126 of 190 unit-price favourable windows, were reproduced before analysis, and a separate implementation checked 487,520 items over all 45 combinations.

At unit prices, $((M/K)G)/Q$ has median 0.98510 and interquartile range 0.97240--0.99070, and $P_0/Q$ has median 0.01289 and interquartile range 0.00808--0.02262. Median candidate inflation is 5.684, preparation gates per match 49.019 and classical cost per match 11.784. Ratios of these medians do not reproduce median Q/C.

\begin{table}[H]
\centering
\renewcommand{\thetable}{S5}
{\footnotesize
\setlength{\tabcolsep}{2pt}
\begin{tabularx}{\linewidth}{>{\hsize=0.842\hsize\raggedright\arraybackslash}X >{\hsize=1.684\hsize\raggedright\arraybackslash}X >{\hsize=0.491\hsize\raggedleft\arraybackslash}X >{\hsize=0.983\hsize\raggedright\arraybackslash}X}
\toprule
\textbf{Workload} & \textbf{Prices / independent preparations} & \textbf{$Q<C$ windows} & \textbf{Interpretation} \\
\midrule
Earlier 7,988-window workload & L1 / R=1 & 260 & One-shot comparison on the earlier workload. \\
Same earlier workload & L1 / R=100 & 15 & Classical query resolution can be reused; quantum outputs must be independently prepared. \\
Brighton, 190 matched windows of the registered workload & L1 / R=1 & 2 & Main logical prices. \\
Same Brighton windows & Unit lookup and geometry / R=1 & 126 & Validation gate of the price analysis; not all-city repetition sensitivity. \\
\bottomrule
\end{tabularx}
}
\caption{Repetition evidence belongs to a different workload. }
\label{tab:S5}
\end{table}

The 7,988-window counts come from an earlier workload, not from the 13,370-window cohort, and do not describe observed municipal request frequency. The deposited tables give the full price grid and the provenance of the repetition counts.

\FloatBarrier
\section*{S6. Does a crossing carry information about background quality?}

The comparison reuses the existing speed and corrected monitoring pairs without new observations or trees. A forward pair has $D_s>0>D_l$, a reverse pair has the opposite signs and a noncrossing pair has the same sign at both ends. No supported endpoint lies exactly at D=0. Both endpoints need support and finite errors.

A stratum fixes the task source, expansion axis, both extents and the unchanged extent. Its crossing worsening rate is up/(up+down), with error ties counted in the audit but excluded from the rate. The control rate is computed among noncrossing pairs of the same stratum and weighted by the stratum's forward-pair count. All 1,484 forward pairs have controls, and no positivity repair, substitute matching or post hoc source removal was used.

Intervals use 5,000 percentile bootstrap draws that resample whole registered dates within each source (PCG64, seed 20260924) and recompute strata and weights in each draw. A source draw without a comparison stays undefined, and family estimates pool forward counts without averaging error magnitudes. All 5,000 family draws were defined, with 925--1,659 contributing forward pairs for speed and 79--407 for monitoring.

\begin{table}[H]
\centering
\renewcommand{\thetable}{S6a}
{\footnotesize
\setlength{\tabcolsep}{2pt}
\begin{tabularx}{\linewidth}{>{\hsize=1.053\hsize\raggedright\arraybackslash}X >{\hsize=1.053\hsize\raggedleft\arraybackslash}X >{\hsize=0.737\hsize\raggedleft\arraybackslash}X >{\hsize=0.737\hsize\raggedleft\arraybackslash}X >{\hsize=1.263\hsize\raggedleft\arraybackslash}X >{\hsize=1.157\hsize\raggedleft\arraybackslash}X}
\toprule
\textbf{Family} & \textbf{Registered / supported pairs} & \textbf{Forward / reverse} & \textbf{Forward worse} & \textbf{Standardized control worse} & \textbf{Difference, percentage points [95\% interval]} \\
\midrule
Speed & 15,432 / 12,912 & 1,242 / 14 & 56.361\% & 56.351\% & 0.010 [-4.416, 4.546] \\
Monitoring & 3,552 / 2,379 & 242 / 19 & 55.372\% & 39.650\% & 15.722 [1.308, 28.287] \\
\bottomrule
\end{tabularx}
}
\caption{Task-family comparisons. }
\label{tab:S6a}
\end{table}

Speed and monitoring have 2,520 and 1,173 unsupported pairs, and 11,656 and 2,118 noncrossing pairs, including 590 and 177 error ties. There are no forward error ties. Comparable strata number 32 of 98 for speed and 8 of 38 for monitoring.

\begin{table}[H]
\centering
\renewcommand{\thetable}{S6b}
{\footnotesize
\setlength{\tabcolsep}{2pt}
\begin{tabularx}{\linewidth}{>{\hsize=1.442\hsize\raggedright\arraybackslash}X >{\hsize=0.673\hsize\raggedleft\arraybackslash}X >{\hsize=0.962\hsize\raggedleft\arraybackslash}X >{\hsize=1.058\hsize\raggedleft\arraybackslash}X >{\hsize=0.865\hsize\raggedleft\arraybackslash}X}
\toprule
\textbf{Family / source} & \textbf{Forward} & \textbf{Positive / registered dates} & \textbf{Difference, pp [95\% interval]} & \textbf{Valid bootstrap draws} \\
\midrule
Speed / Barcelona & 0 & 0 / 6 & --- & 0 / 5,000 \\
Speed / Brighton & 11 & 1 / 8 & +17.99 [+9.18, +24.47] & 3285 / 5,000 \\
Speed / Jinan & 83 & 7 / 8 & +1.76 [-3.99, +6.09] & 5000 / 5,000 \\
Speed / Montréal & 48 & 1 / 8 & -15.59 [-21.60, -4.80] & 3235 / 5,000 \\
Speed / Rio & 339 & 8 / 8 & -1.89 [-11.79, +9.98] & 5000 / 5,000 \\
Speed / Rome & 370 & 8 / 8 & +1.11 [-8.25, +9.02] & 5000 / 5,000 \\
Speed / San Francisco & 375 & 8 / 8 & +0.90 [-4.86, +5.83] & 5000 / 5,000 \\
Speed / Stellenbosch & 0 & 0 / 4 & --- & 0 / 5,000 \\
Speed / Beijing T-Drive & 16 & 2 / 7 & +19.40 [+5.52, +29.49] & 4551 / 5,000 \\
Monitoring / Dublin & 61 & 7 / 8 & -11.73 [-25.34, +3.46] & 5000 / 5,000 \\
Monitoring / Jinan & 91 & 3 / 6 & +20.74 [-0.06, +45.74] & 4916 / 5,000 \\
Monitoring / Portici & 0 & 0 / 6 & --- & 0 / 5,000 \\
Monitoring / Zurich & 90 & 4 / 6 & +29.26 [+1.86, +55.47] & 4993 / 5,000 \\
\bottomrule
\end{tabularx}
}
\caption{Source-level contrasts and finite-date support. }
\label{tab:S6b}
\end{table}

Intervals for sources with one positive date mainly resample a few date patterns. Sources without forward crossings have undefined contrasts, not zero effects, and source intervals are exploratory and unadjusted for multiplicity. A separate audit rebuilt the classifications and standardized counts from the original 18,984 rows and passed 28 checks. An MT19937 sensitivity with seed 20260925 kept the family conclusions, with intervals of -4.388 to 4.422 points for speed and 1.191 to 28.233 for monitoring.

An exploratory speed crossing-rate interval of 0.528--0.598 was not reproduced exactly; the frozen bootstrap gives 0.525182--0.602679, and the record needed to trace the difference was unavailable. The count of 700 of 1,242 reproduced exactly. The manuscript reports the registered interval, and the discrepancy is disclosed rather than tuned away.

\FloatBarrier
\section*{S7. Priced amplitude amplification and the output contract}

Amplitude amplification replaces plain repetition \citep{Brassard2002}. After j rounds it succeeds with probability

\begin{equation}
\sin^2\theta=\frac{K}{M},\qquad \Pr[\text{success after } j \text{ rounds}]=\sin^2\big((2j+1)\theta\big).
\end{equation}

The number of rounds needed therefore grows with the square root of M/K rather than with M/K, but only when K is known. The sensitivity uses the unknown-K randomized schedule of the sealed amplitude-amplification implementation in the study package scale-reversal, following \citet{Boyer1998} and \citet{Brassard2002}. It is not a simple replacement of M/K by its square root. The schedule starts at m=1, draws a uniform random iteration count $j\in\{0,\ldots,w-1\}$ with w=min($\lceil m\rceil$,$\lceil\sqrt{M}\rceil$), and multiplies m by 1.2 after each failure until the cap. K enters only the offline evaluation of expected resources, not the schedule.

\begin{equation}
\begin{aligned}
\theta &= \arcsin\sqrt{(K/M)}, \\
&\frac{1}{2}-\frac{\sin(4w\theta)}{4w\sin 2\theta}.
\end{aligned}
\end{equation}
For the $\theta$ above, success averaged over the iteration count is the expression in the second line, with p=0/1 handled explicitly.
Let A and J be the expected attempts and Grover iterations from the survival-weighted stages. Charges include A+2J preparation and inverse calls, A+J predicates, 2(A+J)+2 lookups, compiled reflections, phase auxiliaries, A measurements, b(A-1) reset work and randomized classical control. At the cap the final stage repeats until success, and L1 prices are applied to this vector.

The alternative is evaluated on the originally selected quantum tree, so it is not an envelope over every schedule and index, and its counts are in Section 3.1 of the main text. No downstream consumer of $S_1$, physical QRAM or fault-tolerant runtime was implemented.

\FloatBarrier
\section*{S8. Retained negative evidence and conference increment}

\begin{table}[H]
\centering
{\footnotesize
\setlength{\tabcolsep}{2pt}
\begin{tabularx}{\linewidth}{>{\hsize=1.109\hsize\raggedright\arraybackslash}X >{\hsize=0.978\hsize\raggedright\arraybackslash}X >{\hsize=0.913\hsize\raggedright\arraybackslash}X}
\toprule
\textbf{Evidence} & \textbf{Status retained} & \textbf{Boundary} \\
\midrule
Paris and Barcelona & No forward crossings at main prices; some at lower prices & Keep them in every denominator. \\
Portici monitoring; Barcelona and Stellenbosch speed & No forward crossings in their task designs & Do not substitute the access-only ledger. \\
Five speed sources & Not costed after qualification & Not zero scientific effects. \\
Full-cohort natural-mechanism test & On hold; prespecified features undefined & Not a rejection of natural mechanisms. \\
Five-fleet local-dimension exploration & Did not recover the consolidation gain & No substitute proxy was tried. \\
Continuous prediction & Worse MAE than size only & Classification improvement is not a cost forecast. \\
Same-answer intervention & One day and shuffle per source, fixed representation & Mobility and index-layout explanations unresolved. \\
Task-frontier exploration & Post hoc, not in the main argument & No quality contract or coherent consumer. \\
\bottomrule
\end{tabularx}
}
\end{table}

The preprint accepted at the Q-Spatial 2026 workshop, co-located with ACM SIGSPATIAL 2026 \citep{Li2026}, already discusses selectivity and overlap. It reports modelled speed-ups in index input-output counts of 2.03 to 64.70 times at 1\% selectivity, and these fell below one for small archives or low selectivities on dense urban data. The present study adds paired physical-window comparisons under one output, the offline route envelope, the price grid and the held-out reconstruction comparison.

\end{document}